\documentclass[preprint,11pt]{revtex4-2}
\usepackage{latexsym,amssymb,makeidx}
\usepackage{epsfig, color, ulem}
\usepackage{graphicx}
\usepackage{dcolumn}
\usepackage{bm}
\usepackage{amsmath}
\usepackage{setspace}

\def\nabl{\mbox{\boldmath$\nabla$}}
\def\D{\mbox{\boldmath${\cal D}$}}
\def\L{\mbox{\boldmath${\cal L}$}}
\def\G{\mbox{\boldmath${\cal G}$}}
\def\taub{\mbox{\boldmath$\tau$}}
\def\phib{\mbox{\boldmath$\Phi$}}
\def\chib{\mbox{\boldmath$\chi$}}
\def\alphab{\mbox{\boldmath$\alpha$}}
\def\betab{\mbox{\boldmath$\beta$}}
\def\varepsilonb{\mbox{\boldmath$\varepsilon$}}
\def\mub{\mbox{\boldmath$\mu$}}
\def\rhob{\mbox{\boldmath$\rho$}}

\begin{document}

\title{Reciprocity in space- and time-variant materials}
\author{Kees Wapenaar and Joeri Brackenhoff}
\affiliation{Department of Geoscience and Engineering, Delft University of Technology, 2600 GA Delft, The Netherlands}

\begin{abstract}
{\small  In a stationary, space-variant material, 
the response between a source and receiver remains unchanged when the positions of the source and receiver are interchanged.
This principle is known as source-receiver reciprocity. 
A similar principle applies to the interchangement of the time instants of the source and  receiver in a homogeneous, time-variant material.
Note, however, that by interchanging the time instants of the source and  receiver, a causal response becomes acausal and vice versa.
In this paper, we derive source-receiver reciprocity relations for materials that are simultaneously space- and time-variant. 
We confirm that the derived relations are consistent with those for the limiting cases of
stationary, space-variant materials and of homogeneous, time-variant materials.
The relations derived in this paper form a basis for generalizing advanced wave-field methodologies, such as time-reversed imaging 
and Green's function retrieval by cross-correlation, to anisotropic, space- and time-variant materials. }
\end{abstract}

\maketitle

\section{Introduction}\label{sec1}

Research on wave propagation and scattering in time-variant materials started in the 1950's \cite{Morgenthaler58IRE}.
References \cite{Caloz2020IEEE1} and \cite{Engheta2023Science} give an overview of the more recent research in this area.
Whereas most applications are directed towards manipulation of electromagnetic waves in metamaterials 
\cite{Mounaix2020NC, Ramaccia2020OL, Apffel2022PRL, Moussa2023NP, Ptitcyn2023IEEE, Stefanini2025PRL}, 
there also exist  numerous applications for mechanical waves in time-variant materials
\cite{Bacot2016NP, Fink2017EPJ,  Peng2020JPC,  Hidalgo2023PRL, Kim2024PRL, Delory2024PRL, Galiana2026JASA}. 
Most of the theory for waves in time-variant materials is restricted to scalar waves \cite{Bal2019SIAM, Garnier2021SIAM, Hayrapetyan2013AP, Wapenaar2025RS},
but the propagation and scattering of 3D vector waves in time-variant materials is investigated as well
\cite{Budko2009PRA, Hoop2014WM, Koutserimpas2020IEEE, Wapenaar2026PIER, Stumpf2026SR, Wapenaar2026arXiv}.

The wave equation for time-variant materials is similar to that for space-variant materials, with the roles of space and time interchanged 
\cite{Mendonca2002PS, Xiao2014OL, Salem2015arXiv, Torrent2018PRB, Caloz2020IEEE2, Wapenaar2024WM, Manen2026PRR, Castaldi2026PRL}. 
We exploited this space-time duality to derive reciprocity theorems for time-variant materials \cite{Wapenaar2024WM}.
It is well-known that in a stationary, space-variant material, 
the response between a source and receiver remains unchanged when the positions of the source and receiver are interchanged
\cite{Rayleigh78Book, Lorentz1895KNAW, Morse53Book, Knopoff59GEO, Landau60Book, Hoop87RS, Fokkema93Book}.
This principle is known as source-receiver reciprocity. Because of the mentioned space-time duality,
a similar source-receiver reciprocity principle applies to the interchangement of the time instants of the source and receiver in a homogeneous, time-variant material.
Note, however, that by interchanging the  time instants of the source and receiver, a causal response becomes acausal and vice versa.
The derivation in reference \cite{Wapenaar2024WM} holds for scalar waves (transverse-electric and transverse-magnetic EM waves, 
horizontally polarized shear waves and acoustic waves) in one-dimensional configurations with spatially constant and arbitrarily time-varying material parameters.
We extended the source-receiver reciprocity principle to scalar waves in two- and three-dimensional homogeneous, time-variant materials \cite{Wapenaar2025RS} and 
to electromagnetic and elastodynamic vector waves in three-dimensional homogeneous, time-variant materials \cite{Wapenaar2026PIER, Wapenaar2026arXiv}.

The aim of this paper is to derive reciprocity theorems for materials that are simultaneously space- and time-variant. This derivation is complicated by the fact
that existing theorems for the limiting cases of stationary, space-variant materials
\cite{Rayleigh78Book, Lorentz1895KNAW, Morse53Book, Knopoff59GEO, Landau60Book, Hoop87RS, Fokkema93Book}
 and of homogeneous, time-variant materials \cite{Wapenaar2025RS, Wapenaar2026PIER, Wapenaar2024WM} are expressed in different wave-field quantities.
 For example, for electromagnetic waves, reciprocity theorems in stationary, space-variant materials are expressed in terms of the electric and magnetic fields strengths
 (${\bf E}$ and ${\bf H}$), whereas reciprocity theorems in homogeneous, time-variant materials are expressed in terms of the electric and magnetic flux densities
 (${\bf D}$ and ${\bf B}$). Being expressed in different  wave-field quantities, 
 these theorems naturally account for the different types of boundary conditions in both classes of materials:
 at space boundaries the tangential components of the field strengths are continuous, whereas at time boundaries the flux densities are continuous
\cite{Morgenthaler58IRE,  Mendonca2002PS, Xiao2014OL, Caloz2020IEEE2}. The question is how to formulate reciprocity theorems
for space- and time-variant materials that account for this difference of wave-field quantities in the limiting situations.
We address this issue by introducing a wave-field potential and deriving
reciprocity theorems for this wave-field potential in space- and time-variant materials. We pay particular attention to the confirmation of the consistency of 
the derived reciprocity theorems with those for the limiting cases of stationary, space-variant materials and of homogeneous, time-variant materials.

In section \ref{Sec1} we review the wave equations for anisotropic, stationary, space-variant materials and for isotropic, homogeneous, time-variant materials, and 
we introduce the wave equation for anisotropic, space- and time-variant materials. 
We use a unified notation, which holds for two- and three-dimensional scalar and vector waves. 
In section \ref{Sec2} we derive unified reciprocity theorems for waves in anisotropic, space- and time-variant materials. 
Analogous to references \cite{Wapenaar2024WM, Hoop87RS, Fokkema93Book, Bojarski83JASA, Hoop95Book, Wapenaar96JASA, Asadchy2020IEEE},
we distinguish between correlation-type and convolution-type reciprocity theorems.
In section \ref{Sec3} we introduce the Green's function for the wave-field potential in anisotropic, space- and time-variant materials
and discuss its relation to the Green's functions for wave fields in anisotropic, stationary, space-variant materials and in isotropic, homogeneous, time-variant materials.
In section \ref{Sec4} we use the reciprocity theorem of the correlation type to derive a source-receiver reciprocity relation for the Green's function
for the wave-field potential in anisotropic, space- and time-variant materials. This relation shows that interchanging the position and time of the source
with the position and time of the receiver turns a causal Green's function into an acausal Green's function and vice versa. We confirm the consistency
with the reciprocity theorems for the special situations of stationary, space-variant materials and homogeneous, time-variant materials.
Furthermore, we use the reciprocity theorem of the convolution type to derive a second source-receiver reciprocity relation for the Green's function
for the wave-field potential in anisotropic, space- and time-variant materials. We show that this relation can be seen as a generalization of 
a classical reciprocity relation presented in 1953 in reference \cite[Section 7.3]{Morse53Book}
for the Green's function of the scalar Helmholtz equation for a stationary material.
We present a numerical example in section \ref{Sec6} and conclusions in section \ref{Sec7}.

\section{Unified equations for waves in anisotropic, space- and time-variant materials}\label{Sec1}

\subsection{Basic equations}\label{Sec1A}

We discuss unified equations for scalar and vector waves in materials that are  space- and time-variant. 
This encompasses two-dimensional (2D) scalar waves (of which the quantities are specified in columns I -- III in Table \ref{table1}),
three-dimensional (3D) scalar waves (column IV) and 3D vector waves (column V).
For the 2D situations, wave propagation and scattering are analyzed in the $x,z$-plane, assuming the 
sources, material parameters and wave fields are independent of the $y$-coordinate. 
For these situations the Cartesian coordinate vector  is defined as ${\bf x}=(x,z)^t$, 
where $t$ (when used as a superscript) denotes transposition. 
For the 3D situations, wave propagation and scattering take place in $x,y,z$-space,
and accordingly the Cartesian coordinate vector  is defined as ${\bf x}=(x,y,z)^t$. 
In all cases, time is denoted by $t$ (used as a variable).

More specifically, the 2D situations that we consider are electromagnetic waves with transverse-electric (TE) and transverse-magnetic (TM) polarization
(columns I and II in Table \ref{table1}), and elastodynamic  horizontally polarized shear (SH) waves (column III);
the 3D situations are  acoustic (AC) scalar waves (column IV) and electromagnetic (EM) vector waves (column V).

\begin{table}[h]
\caption{Specification of the quantities introduced in section \ref{Sec1}.
For 2D-TE (transverse electric), 2D-TM (transverse magnetic) and 3D-EM (electromagnetic) waves, the quantities are 
(components of) electric and magnetic field strengths ${\bf E}$ and ${\bf H}$, electric and magnetic flux densities ${\bf D}$ and ${\bf B}$, 
external electric and magnetic current densities ${\bf J}^{\rm e}$ and ${\bf J}^{\rm m}$, permittivity $\varepsilonb$ and permeability $\mub$.
For 2D-SH (horizontally polarized shear) and 3D-AC (acoustic) waves, the quantities are (components of) 
particle velocity ${\bf v}$, stress $\taub$, mechanical momentum density ${\bf m}$, strain ${\bf e}$, pressure $p$,
cubic dilatation $\Theta$, external force density ${\bf f}$, external deformation-rate density ${\bf h}$, volume injection-rate density $q$, 
mass density $\rhob$, shear modulus $\mub$ and compressibility $\kappa$.}\label{table1}
\begin{tabular}{|c|c|c|c|c|c|}
\hline
&I. 2D-TE &II. 2D-TM&III. 2D-SH&IV. 3D-AC&V. 3D-EM \\
\hline
${\bf P}({\bf x},t)$ &$E_y$&$H_y$&$v_y$&$p$& ${\bf E}$  \\
${\bf Q}({\bf x},t)$ &${\bf H}_0=\tiny{\begin{pmatrix}H_z\\-H_x\end{pmatrix}}$&$-{\bf E}_0=\tiny{\begin{pmatrix}-E_z\\E_x\end{pmatrix}}$&$-\taub_y=\tiny{\begin{pmatrix}-\tau_{yx}\\-\tau_{yz}\end{pmatrix}}$&{\bf v}&{\bf H}\\
${\bf U}({\bf x},t)$ &$D_y$&$B_y$&$m_y$&$-\Theta$& ${\bf D}$ \\
${\bf V}({\bf x},t)$ &${\bf B}_0=\tiny{\begin{pmatrix}B_z\\-B_x\end{pmatrix}}$&$-{\bf D}_0=\tiny{\begin{pmatrix}-D_z\\D_x\end{pmatrix}}$&$-2{\bf e}_y=\tiny{\begin{pmatrix}-2e_{yx}\\-2e_{yz}\end{pmatrix}}$&{\bf m}&{\bf B}\\
${\bf a}({\bf x},t)$ &$-J_y^{\rm e}$&$-J_y^{\rm m}$&$f_y$&$q$&$-{\bf J}^{\rm e}$ \\
${\bf b}({\bf x},t)$ &$-{\bf J}_0^{\rm m}=\tiny{\begin{pmatrix}-J_z^{\rm m}\\J_x^{\rm m}\end{pmatrix}}$&${\bf J}_0^{\rm e}=\tiny{\begin{pmatrix}J_z^{\rm e}\\-J_x^{\rm e}\end{pmatrix}}$&$2{\bf h}_y=\tiny{\begin{pmatrix}2h_{yx}\\2h_{yz}\end{pmatrix}}$&${\bf f}$&$-{\bf J}^{\rm m}$\\
$\D_1$ &$\nabl\cdot$&$\nabl\cdot$&$\nabl\cdot$&$\nabl\cdot$&$-\nabl\times$\\
$\D_2$ &$\nabl$&$\nabl$&$\nabl$&$\nabl$&$\nabl\times$\\
$\alphab({\bf x},t)$ &$\varepsilon$&$\mu$&$\rho$&$\kappa$&$\varepsilonb$\\
$\betab({\bf x},t)$ &$\mub$&$\varepsilonb$&$\mub^{-1}$&$\rhob$&$\mub$\\
$V_{\rm d}({\bf x},t)$ &$\nabl\cdot{\bf B}_0$ &$-\nabl\cdot{\bf D}_0$&$-2\nabl\cdot{\bf e}_y$&$\nabl\cdot{\bf m}$&- \\
$b_{\rm d}({\bf x},t)$ &$-\nabl\cdot{\bf J}_0^{\rm m}$ &$\nabl\cdot{\bf J}_0^{\rm e}$&$2\nabl\cdot{\bf h}_y$&$\nabl\cdot{\bf f}$&-\\
\hline
\end{tabular}
\end{table}

All these wave phenomena are captured by the following unified equations
\cite{Wapenaar2025RS, Wapenaar2026PIER, Hoop95Book, Carcione95WM, Wapenaar2001RS, Carcione2002SGG, Burns2020NJP}
\begin{eqnarray}
\partial_t{\bf U}+\D_1{\bf Q}&=&{\bf a},\label{eq1}\\
\partial_t{\bf V}+\D_2{\bf P}&=&{\bf b},\label{eq2}
\end{eqnarray}
where $\partial_t$ stands for the partial differential operator $\frac{\partial}{\partial t}$, and where $\D_1$ and $\D_2$ are specific spatial differential operators. 
These operators, together with the wave-field quantities ${\bf P}({\bf x},t)$, ${\bf Q}({\bf x},t)$, ${\bf U}({\bf x},t)$ and ${\bf V}({\bf x},t)$, 
and the source functions ${\bf a}({\bf x},t)$ and ${\bf b}({\bf x},t)$, are further specified in Table \ref{table1}.
Note that boldface symbols stand for vectors or matrices. In the unified notation, these boldface symbols also capture scalar quantities 
(which can be seen as $1\times 1$ vectors).
We occasionally use normal (i.e., non-bold) math font when the scalar property of a quantity is explicit (for example, ${\bf P}\to P$, ${\bf U}\to U$, ${\bf a}\to a$ 
and $\alphab \to \alpha$ for the quantities in columns I -- IV of Table \ref{table1}).

\subsection{Constitutive relations}\label{Sec1B}
The wave-field quantities are mutually related via constitutive relations. Assuming the material is instantaneously reacting, the constitutive relations read 
\begin{eqnarray}
{\bf U}&=&\alphab{\bf P},\label{eq3}\\
{\bf V}&=&\betab{\bf Q},\label{eq4}
\end{eqnarray}
where $\alphab({\bf x},t)$ and $\betab({\bf x},t)$ are the space- and time-variant material parameters, specified in Table \ref{table1}. 
When the material is anisotropic, $\alphab({\bf x},t)$ and $\betab({\bf x},t)$ are symmetric tensors, hence
\begin{eqnarray}
\alphab({\bf x},t) &=&\alphab^t({\bf x},t),\label{eq3sym}\\
\betab({\bf x},t) &=&\betab^t({\bf x},t).\label{eq4sym}
\end{eqnarray} 
For isotropic materials, they can be replaced by scalars $\alpha({\bf x},t)$ and $\beta({\bf x},t)$. 
Equations (\ref{eq3}) and (\ref{eq4})  imply that the material has no intrinsic losses.

Before we derive a wave equation that accommodates space- and time-varying parameters, we discuss two limiting situations.
These will be used for the consistency confirmations in sections \ref{Sec3} and \ref{Sec4}.

\subsection{Wave equation for anisotropic, stationary, space-variant materials}\label{Sec1C}

We can use the constitutive relations of equations (\ref{eq3}) and (\ref{eq4}) to eliminate two of the four wave-field quantities from equations (\ref{eq1}) and (\ref{eq2}).
In classical materials, the parameters $\alphab$ and $\betab$ are functions of space but not of time,
i.e., $\alphab({\bf x})$ and $\betab({\bf x})$. Hence,
for these materials, the application of a time-differentiation to both sides of equations (\ref{eq3}) and (\ref{eq4}) yields  
$\partial_t{\bf U}=\alphab({\bf x})\partial_t{\bf P}$ and $\partial_t{\bf V}=\betab({\bf x})\partial_t{\bf Q}$.
We use these expressions to eliminate ${\bf U}$ and ${\bf V}$ from equations (\ref{eq1}) and (\ref{eq2}). 
This leads to the following system of equations for ${\bf P}$ and ${\bf Q}$
\begin{eqnarray}
\alphab({\bf x})\partial_t{\bf P}+\D_1{\bf Q}&=&{\bf a},\label{eq805}\\
\betab({\bf x})\partial_t{\bf Q}+\D_2{\bf P}&=&{\bf b}.\label{eq806}
\end{eqnarray}
This system of coupled first order differential equations underlies wave propagation and scattering in anisotropic, stationary, space-variant materials.
Eliminating ${\bf Q}$ from this system of equations yields the following wave equation for ${\bf P}$
\begin{eqnarray}
\alphab\partial_t^2{\bf P}-\D_1\betab^{-1}\D_2{\bf P}=\partial_t{\bf a}-\D_1\betab^{-1}{\bf b}.\label{eq810}
\end{eqnarray}
The notation in equation (\ref{eq810}) and following should be understood in the sense that differential operators act on all factors to the right of it, hence $\D_1\betab^{-1}\D_2{\bf P}$ stands for 
$\D_1\bigl(\betab^{-1}\D_2{\bf P}\bigr)$, etc. Equation (\ref{eq810}) is the unified second-order wave equation for anisotropic, stationary, space-variant materials. 
Substituting for example the quantities of column IV of Table \ref{table1} into equation (\ref{eq810})
yields the well-known scalar acoustic wave equation 
\begin{eqnarray}
\kappa\partial_t^2p-\nabl\cdot\rhob^{-1}\nabl p=\partial_tq-\nabl\cdot\rhob^{-1}{\bf f}\label{eq811}
\end{eqnarray}
(note that, according to effective medium theory \cite{Schoenberg83JASA}, the mass density $\rhob$ can be represented as an anisotropic tensor). 
Substituting the quantities of column V into equation (\ref{eq810}) yields the vectorial electromagnetic wave equation
\begin{eqnarray}
\varepsilonb\partial_t^2{\bf E}+\nabl\times\mub^{-1}\nabl\times{\bf E}=-\partial_t{\bf J}^{\rm e}-\nabl\times\mub^{-1}{\bf J}^{\rm m}.\label{eq812}
\end{eqnarray}

\subsection{Wave equation for isotropic, homogeneous, time-variant materials}\label{Sec1D}

We use the constitutive relations of equations (\ref{eq3}) and (\ref{eq4}) again to eliminate two of the four wave-field quantities from equations (\ref{eq1}) and (\ref{eq2}).
This time we assume the material is isotropic.
In isotropic, homogeneous, time-variant materials, the parameters $\alpha$ and $\beta$ are  functions of time but not of space, i.e., $\alpha(t)$ and $\beta(t)$.
Hence, for these materials, the application of a space-differentiation to both sides of equations (\ref{eq3}) and (\ref{eq4}) yields  
$\D_2{\bf U}=\alpha(t)\D_2{\bf P}$ and $\D_1{\bf V}=\beta(t)\D_1{\bf Q}$.
We use these expressions to eliminate ${\bf P}$ and ${\bf Q}$ from equations (\ref{eq1}) and (\ref{eq2}). 
This leads to the following system of equations for ${\bf U}$ and ${\bf V}$
\begin{eqnarray}
\partial_t{\bf U}+\frac{1}{\beta(t)}\D_1{\bf V}&=&{\bf a},\label{eq5}\\
\partial_t{\bf V}+\frac{1}{\alpha(t)}\D_2{\bf U}&=&{\bf b}.\label{eq6}
\end{eqnarray}
This system of coupled first order differential equations underlies wave propagation and scattering in isotropic, homogeneous, time-variant materials.
Eliminating ${\bf V}$ from this system of equations yields the following wave equation for ${\bf U}$
\begin{eqnarray}
\partial_t\beta\partial_t{\bf U}-\alpha^{-1}\D_1\D_2{\bf U}=\partial_t\beta{\bf a}-\D_1{\bf b}.\label{eq13}
\end{eqnarray}
Here $\partial_t\beta\partial_t{\bf U}$ stands for $\partial_t(\beta\partial_t{\bf U})$, etc. 
Equation (\ref{eq13}) is a unified second-order wave equation for homogeneous, time-variant materials. 
It covers the scalar wave equation used in references \cite{Garnier2021SIAM, Wapenaar2025RS, Torrent2018PRB} and the 
vectorial wave equation used in references \cite{Budko2009PRA, Hoop2014WM, Koutserimpas2020IEEE, Wapenaar2026PIER}.

Comparing equation (\ref{eq13}) with its counterpart for stationary, space-variant materials (equation (\ref{eq810})), we observe (apart from other differences) that the positions of
$\alpha$ and $\beta$ on the left-hand sides are interchanged.
To improve the resemblance, we derive an alternative wave equation  for homogeneous, time-variant materials, 
by eliminating ${\bf U}$ from equations (\ref{eq5}) and (\ref{eq6}). This yields the following wave equation for ${\bf V}$
\begin{eqnarray}
\partial_t\alpha\partial_t{\bf V}-\beta^{-1}\D_2\D_1{\bf V}=-\D_2{\bf a}+\partial_t\alpha{\bf b}.\label{eq813}
\end{eqnarray}
Here the parameters $\alpha$ and $\beta$ on the left-hand side appear at similar positions as in equation (\ref{eq810}), but now the equation
does not reduce to a scalar wave equation for the wave phenomena in columns I -- IV of Table \ref{table1}. 
This is remedied by applying, for these wave phenomena, the operator $\D_1=\nabl\cdot$ to all terms of equation (\ref{eq813}). This yields
\begin{eqnarray}
\partial_t\alpha\partial_tV_{\rm d}-\beta^{-1}\nabl\cdot\nabl V_{\rm d}=-\nabl\cdot\nabl a+\partial_t\alpha b_{\rm d},\label{eq813b}
\end{eqnarray}
where
\begin{eqnarray}
V_{\rm d}&=&\nabl\cdot{\bf V},\label{eq717}\\
b_{\rm d}&=&\nabl\cdot{\bf b}.\label{eq718}
\end{eqnarray}
Here the subscript ${\rm d}$ denotes that $V_{\rm d}$ and $b_{\rm d}$ are the divergences of ${\bf V}$ and ${\bf d}$, respectively.
Hence, equation (\ref{eq813b}) is a scalar wave equation for the wave phenomena in columns I -- IV of Table \ref{table1}.
Substituting for example the quantities of column IV  into equation (\ref{eq813b}) yields the scalar acoustic wave equation 
\begin{eqnarray}
\partial_t\kappa\partial_tm_{\rm d}-\rho^{-1}\nabl\cdot\nabl m_{\rm d}=-\nabl\cdot\nabl q+\partial_t\kappa f_{\rm d},\label{eq814}
\end{eqnarray}
with $m_{\rm d}=\nabl\cdot{\bf m}$ and  $f_{\rm d}=\nabl\cdot{\bf f}$.
On the other hand, substituting the quantities of column V into equation (\ref{eq813}) yields the vectorial electromagnetic wave equation
\begin{eqnarray}
\partial_t\varepsilon\partial_t{\bf B}+
\mu^{-1}\nabl\times\nabl\times{\bf B}=\nabl\times{\bf J}^{\rm e}-\partial_t\varepsilon{\bf J}^{\rm m}.\label{eq813c}
\end{eqnarray}

\subsection{Wave equation for anisotropic, space- and time-variant materials}\label{Sec1E}

The unified wave equation for stationary, space-variant materials (equation (\ref{eq810})), and 
that for homogeneous, time-variant materials (equation (\ref{eq813}) or (\ref{eq813b})),
have similar forms, but they govern different wave-field quantities (${\bf P}({\bf x},t)$ versus  ${\bf V}({\bf x},t)$ or $V_{\rm d}({\bf x},t)$, respectively).
Obviously, a wave equation for materials that are simultaneously space- and time-variant, cannot be expressed in either ${\bf P}({\bf x},t)$ or ${\bf V}_{({\rm d})}({\bf x},t)$.
Instead, we express ${\bf P}({\bf x},t)$ and ${\bf V}({\bf x},t)$ in terms of a wave-field potential $\phib({\bf x},t)$ and derive a wave equation for this potential.
Consider the following expressions
\begin{eqnarray}
{\bf P}&=&\partial_t\phib,\label{eq905}\\
{\bf V}&=&-\D_2\phib.\label{eq906b}
\end{eqnarray}
Note that, according to equation (\ref{eq905}), $\phib$ is a potential for the wave-field quantity ${\bf P}$, which in section \ref{Sec1C} is one of the
quantities considered in space-variant materials. At the same time, according to equation (\ref{eq906b}), $\phib$ is also a 
potential for the wave-field quantity ${\bf V}$, which in section \ref{Sec1D} is one of the quantities considered in time-variant materials.

It is easily seen that equations (\ref{eq905}) and (\ref{eq906b}) are consistent with equation (\ref{eq2}), with the source term ${\bf b}$ set to zero. 
Note that for the wave phenomena in columns I -- IV of Table \ref{table1}, the potential
$\Phi$ is a scalar function, whereas for the 3D-EM waves in column V it is a vector function
(in the latter case, $\phib$ corresponds to minus the magnetic vector potential ${\bf A}$ \cite{Landau60Book}).
For non-zero ${\bf b}$, we introduce a source potential $\chib({\bf x},t)$ via 
\begin{eqnarray}
{\bf b}=\partial_t\chib
\end{eqnarray}
and extend equation (\ref{eq906b}) to
\begin{eqnarray}
{\bf V}&=&-\D_2\phib+\chib.\label{eq907}
\end{eqnarray}
The source potential $\chib$ is a vector function for all wave phenomena in Table \ref{table1}.

Substituting equations (\ref{eq905}) and (\ref{eq907}) into equations (\ref{eq3}) and (\ref{eq4}),
where $\alphab({\bf x},t)$ and $\betab({\bf x},t)$ are space- and time-variant material parameters, yields
\begin{eqnarray}
{\bf U}&=&\alphab\partial_t\phib,\label{eq908}\\
{\bf Q}&=&-\betab^{-1}\D_2\phib+\betab^{-1}\chib.\label{eq909}
\end{eqnarray}
Finally, substituting these equations into equation (\ref{eq1}) gives
\begin{eqnarray}
\partial_t\alphab\partial_t\phib-\D_1\betab^{-1}\D_2\phib={\bf a}-\D_1\betab^{-1}\chib.\label{eq910}
\end{eqnarray}
This is the unified second-order wave equation for space- and time-variant materials. Equation (\ref{eq910}) can be written as
\begin{eqnarray}
\L\phib={\bf s},\label{eq911}
\end{eqnarray}
with
\begin{eqnarray}
\L&=&\partial_t\alphab\partial_t-\D_1\betab^{-1}\D_2,\label{eq912}\\
{\bf s}&=&{\bf a}-\D_1\betab^{-1}\chib.\label{eq913}
\end{eqnarray}
The material parameters $\alphab({\bf x},t)$ and $\betab({\bf x},t)$ are arbitrary, continuously varying functions of space and time. 
Note that for anisotropic, stationary, space-variant materials, with $\alphab({\bf x})$ and $\betab({\bf x})$, operator $\L$ reduces to the operator acting on ${\bf P}$ in equation (\ref{eq810}).
On the other hand, for isotropic, homogeneous, time-variant materials, with scalar parameters $\alpha(t)$ and $\beta(t)$, operator $\L$ reduces to the operator acting 
on $V_{\rm d}$ in equation (\ref{eq813b}) for the wave phenomena in columns I -- IV of Table \ref{table1}, or to the operator acting on
${\bf V}$ in equation (\ref{eq813}) for the 3D-EM waves in column V (note that in the latter case we have $\D_1\D_2=\D_2\D_1=-\nabl\times\nabl\times$). 
We use these properties in section \ref{Sec3} to compare the Green's functions of wave equations (\ref{eq810}), (\ref{eq813}), (\ref{eq813b}) and (\ref{eq911}).
This forms a basis for section \ref{Sec4}, where the reciprocity properties of these Green's functions are compared.

\subsection{Boundary conditions}

In anisotropic, stationary, space-variant materials, equations (\ref{eq805}) and (\ref{eq806}) govern wave propagation and scattering
of the wave-field quantities ${\bf P}({\bf x},t)$ and ${\bf Q}({\bf x},t)$.
The material parameters $\alphab({\bf x})$ and $\betab({\bf x})$ are assumed to vary continuously with position ${\bf x}$. 
When the material contains space boundaries with normal vector ${\bf n}$, equations (\ref{eq805}) and (\ref{eq806})
are supplemented with boundary conditions. For the wave phenomena in columns I -- IV of Table \ref{table1}, $P({\bf x},t)$ and ${\bf Q}({\bf x},t)\cdot{\bf n}$ 
are continuous over a space boundary.
For the 3D-EM waves  in column V, ${\bf P}({\bf x},t)\times{\bf n}$ and ${\bf Q}({\bf x},t)\times{\bf n}$ 
are continuous over a space boundary.

In isotropic, homogeneous, time-variant materials, equations (\ref{eq5}) and (\ref{eq6}) govern wave propagation and scattering
of the wave-field quantities ${\bf U}({\bf x},t)$ and ${\bf V}({\bf x},t)$.
The material parameters $\alpha(t)$ and $\beta(t)$ are assumed to vary continuously with time $t$. 
When the material contains time boundaries, equations (\ref{eq5}) and (\ref{eq6}) 
are supplemented with boundary conditions. For all wave phenomena in Table \ref{table1}, ${\bf U}({\bf x},t)$ and ${\bf V}({\bf x},t)$ are continuous over a time boundary
\cite{Morgenthaler58IRE, Hoop2014WM, Mendonca2002PS, Xiao2014OL, Caloz2020IEEE2}.

In anisotropic, space- and time-variant materials, equation (\ref{eq910}) governs wave propagation and scattering
of the wave-field potential $\phib({\bf x},t)$. 
The material parameters $\alphab({\bf x},t)$ and $\betab({\bf x},t)$ are assumed to vary continuously with position ${\bf x}$ and time $t$. 
When the material contains a combination of space and time boundaries, the wave equation needs to be supplemented with boundary conditions.
It is beyond the scope of this paper to treat boundary conditions in space- and time-variant materials in a general way. We consider a few special cases.
For the limiting situation of a pure space boundary in an otherwise space- and time-variant material, consider the relation ${\bf P}({\bf x},t)=\partial_t\phib({\bf x},t)$
(equation (\ref{eq905})).
For the wave phenomena in columns I -- IV in Table \ref{table1}, $P({\bf x},t)$ is continuous over a space boundary for all $t$
at both sides of the boundary, hence, 
its primitive $\Phi({\bf x},t)$ is also continuous over a space boundary.
For the 3D-EM waves  in column V, ${\bf P}({\bf x},t)\times{\bf n}$ is continuous over a space boundary for all $t$, hence, 
its primitive $\phib({\bf x},t)\times{\bf n}$ is also continuous over a space boundary.
On the other hand, for the limiting situation of a pure time boundary in an otherwise space- and time-variant material, 
consider the relation ${\bf V}({\bf x},t)=-\D_2\phib({\bf x},t)$ (equation (\ref{eq906b})).
For all wave phenomena in Table \ref{table1}, ${\bf V}({\bf x},t)$  is continuous over a time boundary for all ${\bf x}$ 
at both sides of the boundary,
hence, its primitive $\phib({\bf x},t)$ is also continuous over a time boundary.
At the corner of a space boundary and a time boundary, the space and time boundary conditions are inconsistent. 
Reference \cite{Stefanini2025PRL} shows that this can be resolved by placing an effective source term at the space-time corner.
We leave the treatment of general boundary conditions in space- and time-variant materials for future research. 
Hence, the  theory in this paper covers continuously varying parameters $\alphab({\bf x},t)$ and $\betab({\bf x},t)$,
pure space boundaries, pure time boundaries and smoothed versions of space-time boundaries, 
but arbitrary step-like space-time boundaries are excluded.

\section{Unified reciprocity theorems for anisotropic, space- and time-variant materials}\label{Sec2}

\subsection{Reciprocity theorem of the correlation type}\label{Sec2a}

Reciprocity theorems interrelate wave fields in two different states.
Usually, the material parameters in both states are taken stationary and space-variant 
\cite{Rayleigh78Book, Lorentz1895KNAW, Morse53Book, Knopoff59GEO, Landau60Book, Hoop87RS, Fokkema93Book}.
Recently, we derived reciprocity theorems for isotropic, homogeneous, time-variant materials \cite{Wapenaar2025RS, Wapenaar2026PIER, Wapenaar2024WM}. 
Here we derive a unified reciprocity theorem for anisotropic, space- and time-variant materials. 

We consider two mutually independent states, which we distinguish with subscripts $A$ and $B$. 
For these states we have the following wave equations
\begin{eqnarray}
\L_A\phib_A&=&{\bf s}_A,\label{eq330}\\
\L_B\phib_B&=&{\bf s}_B.\label{eq331}
\end{eqnarray}
In the most general case, not only the sources (${\bf s}_A$ and ${\bf s}_B$) and wave fields ($\phib_A$ and $\phib_B$) are different in the two states, but also the 
material parameters may be different. Hence, the material parameters in $\L_A$ are denoted as $\alphab_A$ and $\betab_A$, 
whereas those in $\L_B$ are denoted as $\alphab_B$ and $\betab_B$.

Our starting point for the derivation is the following expression 
\begin{eqnarray}
\phib_A\cdot\L_B\phib_B - \phib_B\cdot\L_A\phib_A = \phib_A\cdot{\bf s}_B -  \phib_B\cdot{\bf s}_A.\label{eq332}
\end{eqnarray}
Note that for the wave-phenomena in columns I -- IV of Table \ref{table1}, all quantities in this expression are scalars, so for these phenomena the dots can be omitted.
For convenience, we rewrite  equation (\ref{eq332})  as 
\begin{eqnarray}
N_t - N_x = \phib_A\cdot{\bf s}_B -  \phib_B\cdot{\bf s}_A,\label{eq333}
\end{eqnarray}
where
\begin{eqnarray}
N_t&=&\phib_A\cdot\L_{t,B}\phib_B - \phib_B\cdot\L_{t,A}\phib_A,\label{eq334}\\
N_x&=&\phib_A\cdot\L_{x,B}\phib_B - \phib_B\cdot\L_{x,A}\phib_A,\label{eq335}
\end{eqnarray}
with
\begin{eqnarray}
&\L_{t,B}=\partial_t\alphab_B\partial_t,\quad \L_{t,A}=\partial_t\alphab_A\partial_t,&\label{eq336}\\
&\L_{x,B}=\D_1\betab_B^{-1}\D_2,\quad \L_{x,A}=\D_1\betab_A^{-1}\D_2.&\label{eq337}
\end{eqnarray}
For the analysis of $N_t$, we use the following form of the product rule for differentiation 
\begin{eqnarray}
{\bf g}\cdot\partial_t{\bf h}=\partial_t({\bf g}\cdot{\bf h})-(\partial_t{\bf g})\cdot{\bf h},\label{eq338}
\end{eqnarray}
where ${\bf g}({\bf x},t)$ and ${\bf h}({\bf x},t)$ are space- and time-dependent functions.
We thus obtain (using that $\alphab_A$ is symmetric, as formulated by equation (\ref{eq3sym}))
\begin{eqnarray}
N_t&=&\phib_A\cdot\partial_t(\alphab_B\partial_t\phib_B) - \phib_B\cdot\partial_t(\alphab_A\partial_t\phib_A)\nonumber\\
&=&\partial_tK_t-(\partial_t\phib_A)\cdot\alphab_B\partial_t\phib_B+(\partial_t\phib_B)\cdot\alphab_A\partial_t\phib_A\nonumber\\
&=&\partial_tK_t-(\partial_t\phib_A)\cdot(\alphab_B-\alphab_A)\partial_t\phib_B,\label{eq339}
\end{eqnarray}
with
\begin{eqnarray}
K_t=\phib_A\cdot\alphab_B\partial_t\phib_B - \phib_B\cdot\alphab_A\partial_t\phib_A.\label{eq340}
\end{eqnarray}
For the analysis of $N_x$, we use for the wave-phenomena in columns I -- IV of Table \ref{table1}
\begin{eqnarray}
g\nabl\cdot{\bf h}=\nabl\cdot(g{\bf h})-(\nabl g)\cdot{\bf h},\label{eq341}
\end{eqnarray}
and for the 3D-EM waves in column V
\begin{eqnarray}
{\bf g}\cdot\nabl\times{\bf h}=-\nabl\cdot({\bf g}\times{\bf h})+(\nabl\times{\bf g})\cdot{\bf h}.\label{eq342}
\end{eqnarray}
We thus obtain (using that $\betab_A$ is symmetric, as formulated by equation (\ref{eq4sym}))
\begin{eqnarray}
N_x&=&\phib_A\cdot\D_1\betab_B^{-1}\D_2\phib_B - \phib_B\cdot\D_1\betab_A^{-1}\D_2\phib_A\nonumber\\
&=&\nabl\cdot{\bf K}_x-(\D_2\phib_A)\cdot\betab_B^{-1}\D_2\phib_B+(\D_2\phib_B)\cdot\betab_A^{-1}\D_2\phib_A\nonumber\\
&=&\nabl\cdot{\bf K}_x-(\D_2\phib_A)\cdot\bigl(\betab_B^{-1}-\betab_A^{-1}\bigr)\D_2\phib_B,\label{eq343}
\end{eqnarray}
with, for the wave-phenomena in columns I -- IV in Table \ref{table1},
\begin{eqnarray}
{\bf K}_x=\Phi_A\betab_B^{-1}\nabl\Phi_B-\Phi_B\betab_A^{-1}\nabl\Phi_A, \label{eq344}
\end{eqnarray}
or, for the 3D-EM waves in column V, 
\begin{eqnarray}
{\bf K}_x=\phib_A\times\betab_B^{-1}\nabl\times\phib_B-\phib_B\times\betab_A^{-1}\nabl\times\phib_A.\label{eq345}
\end{eqnarray}
Substituting equations (\ref{eq339}) and (\ref{eq343}) into equation (\ref{eq333}) yields
\begin{eqnarray}
\partial_tK_t - \nabl\cdot{\bf K}_x &=& \phib_A\cdot{\bf s}_B -  \phib_B\cdot{\bf s}_A +(\partial_t\phib_A)\cdot(\alphab_B-\alphab_A)\partial_t\phib_B\nonumber\\
&-& (\D_2\phib_A)\cdot\bigl(\betab_B^{-1}-\betab_A^{-1}\bigr)\D_2\phib_B.\label{eq346}
\end{eqnarray}
This is a local  reciprocity theorem for space- and time-variant materials. 
Next, we integrate both sides of this theorem over space and time.
The time integration starts at $t_b$ and ends at $t_e$, with the subscripts $b$ and $e$ standing for ``begin'' and ``end''.
For the space integration, we define a domain $\mathbb{D}$ enclosed by a boundary $\partial\mathbb{D}$, with outward pointing normal vector
${\bf n}$. For the 2D situations (columns I -- III of Table \ref{table1}), the domain $\mathbb{D}$ is 2D, its boundary $\partial\mathbb{D}$ is a closed curve in the
$x,z$-plane, and the normal vector is defined as ${\bf n}=(n_x,n_z)^t$.
For the 3D situations (columns IV and V of Table \ref{table1}), the domain $\mathbb{D}$ is 3D, its boundary $\partial\mathbb{D}$ is a closed surface in 
$x,y,z$-space, and the normal vector is defined as ${\bf n}=(n_x,n_y,n_z)^t$. 
Carrying out the mentioned integrations, and applying the theorem of Gauss to the second term on the left-hand side, we obtain
\begin{eqnarray}
&&\hspace{-0.8cm}\int_{\mathbb{D}}\Bigl[K_t\Bigr]_{t_b}^{t_e}{\rm d}{\bf x} - \int_{t_b}^{t_e}{\rm d}t\oint_{\partial\mathbb{D}}{\bf K}_x\cdot{\bf n}{\rm d}{\bf x} =
\int_{t_b}^{t_e}{\rm d}t\int_{\mathbb{D}} \bigl(\phib_A\cdot{\bf s}_B-\phib_B\cdot{\bf s}_A\bigr){\rm d}{\bf x}\nonumber\\
&&\hspace{-0.8cm}+\int_{t_b}^{t_e}{\rm d}t\int_{\mathbb{D}}\Bigl( (\partial_t\phib_A)\cdot(\alphab_B-\alphab_A)\partial_t\phib_B
- (\D_2\phib_A)\cdot\bigl(\betab_B^{-1}-\betab_A^{-1}\bigr)\D_2\phib_B\Bigr){\rm d}{\bf x}.\nonumber\\
\label{eq347}
\end{eqnarray}
This is the global correlation-type reciprocity theorem for anisotropic, space- and time-variant materials.
We speak of correlation type, because the time integration of products like $\phib_A\cdot{\bf s}_B$ are correlations for zero time-shift. 
We use this theorem in section \ref{Sec4a} to derive a source-receiver reciprocity relation.

\subsection{Analysis of the correlation-type boundary integral}
We analyze the second term on the left-hand side of equation (\ref{eq347}) 
for the case that the material at and outside $\partial\mathbb{D}$ is isotropic, 
homogeneous, stationary, and source-free, and assuming that the parameters are the same in both states.
Hence, we take $\alphab_A({\bf x},t)=\alphab_B({\bf x},t)=\alpha_0{\bf I}$ and $\betab_A({\bf x},t)=\betab_B({\bf x},t)=\beta_0{\bf I}$ 
at and outside $\partial\mathbb{D}$, where ${\bf I}$ is an identity matrix of appropriate size.
With these choices, all terms in ${\bf K}_x$ (i.e., the terms on the right-hand sides of equations (\ref{eq344}) and (\ref{eq345})) consist of products of two 
(instead of three) space- and time-dependent functions.
This implies that, when we replace $t_b$ and $t_e$ in equation (\ref{eq347}) by $-\infty$ and $\infty$, respectively, 
we can use Parseval's theorem to the second term on the left-hand side.
Parseval's theorem reads
\begin{eqnarray}
\int_{-\infty}^{\infty}g(t)h(t){\rm d}t=\frac{1}{2\pi}\int_{-\infty}^{\infty}\hat g^*(\omega)\hat h(\omega){\rm d}\omega,
\end{eqnarray}
where $\hat g(\omega)$ and $\hat h(\omega)$ are the Fourier transforms of $g(t)$ and $h(t)$, $\omega$ denotes angular frequency,
and $*$ (when used as a superscript) denotes complex conjugation.
Hence, applying Parseval's theorem to the second term on the left-hand side of equation (\ref{eq347}), we obtain
\begin{eqnarray}
\int_{-\infty}^{\infty}{\rm d}t\oint_{\partial\mathbb{D}}{\bf K}_x({\bf x},t)\cdot{\bf n}{\rm d}{\bf x} = 
\frac{1}{2\pi}\int_{-\infty}^{\infty}{\rm d}\omega\oint_{\partial\mathbb{D}}{\bf K}_x({\bf x},\omega)\cdot{\bf n}{\rm d}{\bf x},\label{eq349}
\end{eqnarray}
where, for the wave-phenomena in columns I -- IV in Table \ref{table1},
\begin{eqnarray}
{\bf K}_x({\bf x},\omega)=\beta_0^{-1}\bigl(\hat\Phi_A^*\nabl\hat\Phi_B-\hat\Phi_B\nabl\hat\Phi_A^*\bigr), \label{eq350}
\end{eqnarray}
and for the 3D-EM waves in column V
\begin{eqnarray}
{\bf K}_x({\bf x},\omega)=\beta_0^{-1}\bigl(\hat\phib_A^*\times\nabl\times\hat\phib_B-\hat\phib_B\times\nabl\times\hat\phib_A^*\bigr).\label{eq351}
\end{eqnarray}
Because, at and outside $\partial\mathbb{D}$, the wave fields $\hat\phib_A$ and $\hat\phib_B$
obey a wave equation for an isotropic, stationary, homogeneous and source-free material, we can use classical results from wave theory to analyze
the boundary integral $\oint_{\partial\mathbb{D}}{\bf K}_x({\bf x},\omega)\cdot{\bf n}{\rm d}{\bf x}$. This boundary integral does not change
when $\partial\mathbb{D}$ is replaced by a circle (for the 2D situation) or a sphere (for the 3D situation) with infinite radius \cite{Fokkema93Book, Bleistein84Book}.
Using the far-field expressions for $\hat\phib_A^*$ and $\hat\phib_B$, it thus follows that the boundary integral vanishes when 
$\hat\phib_A^*$ and $\hat\phib_B$ are both outward propagating. Because complex conjugation changes the propagation direction,
we conclude that the boundary integral vanishes when $\hat\phib_A$ propagates inward and $\hat\phib_B$ propagates outward.
This condition for the wave fields in the frequency domain is equivalent with the condition that in the time domain $\phib_B({\bf x},t)$ is a causal
wave field, radiated by sources in $\mathbb{D}$, whereas $\phib_A({\bf x},t)$ is an acausal wave field, absorbed by sinks in $\mathbb{D}$.
Hence, under these conditions, the second term on the left-hand side of equation (\ref{eq347}) vanishes.
Another consequence of these (a)causality conditions is that $\phib_A({\bf x},t)=\partial_t\phib_A({\bf x},t)=0$ for $t\to\infty$
and $\phib_B({\bf x},t)=\partial_t\phib_B({\bf x},t)=0$ for $t\to-\infty$.
Hence, the first term on the left-hand side of equation (\ref{eq347}) vanishes as well.
We use these properties in the analysis of the source-receiver reciprocity relation in section \ref{Sec4a}.

\subsection{Reciprocity theorem of the convolution type}\label{Sec2b}

We derive a second reciprocity theorem along the same lines as in section \ref{Sec2a}, but we replace the quantities in state $A$ by their time reversals.
Hence, for state $A$ we replace wave equation (\ref{eq330}) by
\begin{eqnarray}
\L_A({\bf x},-t)\phib_A({\bf x},-t)={\bf s}_A({\bf x},-t),\label{eq201}
\end{eqnarray}
with $\L_A({\bf x},-t)$ defined as
\begin{eqnarray}
\L_A({\bf x},-t)&=&\partial_t\alphab_A({\bf x},-t)\partial_t-\D_1\betab_A^{-1}({\bf x},-t)\D_2.\label{eq202}
\end{eqnarray}
For state $B$ we use again wave equation (\ref{eq331}).

For the following analysis, we abbreviate equation (\ref{eq201}) as
\begin{eqnarray}
\L_{A,r}\phib_{A,r}={\bf s}_{A,r},\label{eq203}
\end{eqnarray}
with
\begin{eqnarray}
\L_{A,r}&=&\partial_t\alphab_{A,r}\partial_t-\D_1\betab_{A,r}^{-1}\D_2,\label{eq204}
\end{eqnarray}
where
\begin{eqnarray}
&\phib_{A,r}({\bf x},t)=\phib_A({\bf x},-t),\quad
{\bf s}_{A,r}({\bf x},t)={\bf s}_A({\bf x},-t),&\label{eq205}\\
&\alphab_{A,r}({\bf x},t)=\alphab_A({\bf x},-t),\quad
\betab_{A,r}({\bf x},t)=\betab_A({\bf x},-t).&\label{eq206}
\end{eqnarray}
Hence, the subscript $r$ denotes the reversal of time. 

Our starting point for the derivation is the following expression 
\begin{eqnarray}
\phib_{A,r}\cdot\L_B\phib_B - \phib_B\cdot\L_{A,r}\phib_{A,r} = \phib_{A,r}\cdot{\bf s}_B -  \phib_B\cdot{\bf s}_{A,r}.\label{eq207}
\end{eqnarray}
This is analogous to  reference \cite[Chapter 7]{Morse53Book}, which uses a similar approach for time-invariant materials.
Following the same steps as in section \ref{Sec2a}, with the quantities in state $A$ replaced by their time reversals, we obtain instead of equation (\ref{eq346})
 \begin{eqnarray}
\partial_tK_t^r - \nabl\cdot{\bf K}_x^r &=& \phib_{A,r}\cdot{\bf s}_B -  \phib_B\cdot{\bf s}_{A,r} +
(\partial_t\phib_{A,r})\cdot(\alphab_B-\alphab_{A,r})\partial_t\phib_B\nonumber\\
&-& (\D_2\phib_{A,r})\cdot\bigl(\betab_B^{-1}-\betab_{A,r}^{-1}\bigr)\D_2\phib_B,\label{eq208}
\end{eqnarray}
with
\begin{eqnarray}
K_t^r=\phib_{A,r}\cdot\alphab_B\partial_t\phib_B - \phib_B\cdot\alphab_{A,r}\partial_t\phib_{A,r}\label{eq209}
\end{eqnarray}
and, for the wave-phenomena in columns I -- IV in Table \ref{table1},
\begin{eqnarray}
{\bf K}_x^r=\Phi_{A,r}\betab_B^{-1}\nabl\Phi_B-\Phi_B\betab_{A,r}^{-1}\nabl\Phi_{A,r}, \label{eq210}
\end{eqnarray}
or, for the 3D-EM waves in column V,
\begin{eqnarray}
{\bf K}_x^r=\phib_{A,r}\times\betab_B^{-1}\nabl\times\phib_B-\phib_B\times\betab_{A,r}^{-1}\nabl\times\phib_{A,r}.\label{eq211}
\end{eqnarray}
Equation (\ref{eq208}) is a local reciprocity theorem for space- and time-variant materials. 
Next, similar as in section \ref{Sec2a}, we integrate both sides of this theorem over space and time and apply the theorem of Gauss to the second term 
on the left-hand side. This yields
\begin{eqnarray}
&&\hspace{-0.8cm}\int_{\mathbb{D}}\Bigl[K_t^r\Bigr]_{t_b}^{t_e}{\rm d}{\bf x} - \int_{t_b}^{t_e}{\rm d}t\oint_{\partial\mathbb{D}}{\bf K}_x^r\cdot{\bf n}{\rm d}{\bf x} =
\int_{t_b}^{t_e}{\rm d}t\int_{\mathbb{D}} \bigl(\phib_{A,r}\cdot{\bf s}_B-\phib_B\cdot{\bf s}_{A,r}\bigr){\rm d}{\bf x}\nonumber\\
&&\hspace{-0.8cm}+\int_{t_b}^{t_e}{\rm d}t\int_{\mathbb{D}}\Bigl( (\partial_t\phib_{A,r})\cdot(\alphab_B-\alphab_{A,r})\partial_t\phib_B
- (\D_2\phib_{A,r})\cdot\bigl(\betab_B^{-1}-\betab_{A,r}^{-1}\bigr)\D_2\phib_B\Bigr){\rm d}{\bf x}.\nonumber\\
\label{eq212}
\end{eqnarray}
This is the global convolution-type reciprocity theorem for anisotropic, space- and time-variant materials. 
We speak of convolution type, because the time integration of products like $\phib_{A,r}\cdot{\bf s}_B$ are convolutions for zero time-shift. 
We use this theorem in section \ref{Sec4b} to derive a second source-receiver reciprocity relation.
 
 \subsection{Analysis of the convolution-type boundary integral}
 We analyze the second term on the left-hand side of equation (\ref{eq212}) 
for the case that the material at and outside $\partial\mathbb{D}$ is isotropic, 
stationary, homogeneous, and source-free, and assuming that the parameters are the same in both states.
Hence, we take $\alphab_{A,r}({\bf x},t)=\alphab_B({\bf x},t)=\alpha_0{\bf I}$ and $\betab_{A,r}({\bf x},t)=\betab_B({\bf x},t)=\beta_0{\bf I}$ 
at and outside $\partial\mathbb{D}$. Moreover, we replace $t_b$ and $t_e$ in equation (\ref{eq212}) by $-\infty$ and $\infty$.
This time we use the following form of Parseval's theorem 
\begin{eqnarray}
\int_{-\infty}^{\infty}g(-t)h(t){\rm d}t=\frac{1}{2\pi}\int_{-\infty}^{\infty}\hat g(\omega)\hat h(\omega){\rm d}\omega,\label{eq213}
\end{eqnarray}
and apply it to the second term on the left-hand side of equation (\ref{eq212}). This yields
\begin{eqnarray}
\int_{-\infty}^{\infty}{\rm d}t\oint_{\partial\mathbb{D}}{\bf K}_x^r({\bf x},t)\cdot{\bf n}{\rm d}{\bf x} = 
\frac{1}{2\pi}\int_{-\infty}^{\infty}{\rm d}\omega\oint_{\partial\mathbb{D}}{\bf K}_x^r({\bf x},\omega)\cdot{\bf n}{\rm d}{\bf x},\label{eq214}
\end{eqnarray}
where, for the wave-phenomena in columns I -- IV in Table \ref{table1},
\begin{eqnarray}
{\bf K}_x^r({\bf x},\omega)=\beta_0^{-1}\bigl(\hat\Phi_A\nabl\hat\Phi_B-\hat\Phi_B\nabl\hat\Phi_A\bigr), \label{eq215}
\end{eqnarray}
and for the 3D-EM waves in column V
\begin{eqnarray}
{\bf K}_x^r({\bf x},\omega)=\beta_0^{-1}\bigl(\hat\phib_A\times\nabl\times\hat\phib_B-\hat\phib_B\times\nabl\times\hat\phib_A\bigr).\label{eq216}
\end{eqnarray}
In comparison with equations (\ref{eq350}) and (\ref{eq351}), 
note the absence of complex conjugation signs at the wave fields $\hat\phib_A$ in the right-hand sides of equations (\ref{eq215}) and (\ref{eq216}).
Using similar arguments as in section \ref{Sec2a},
the boundary integral $\oint_{\partial\mathbb{D}}{\bf K}_x^r({\bf x},\omega)\cdot{\bf n}{\rm d}{\bf x}$ does not change
when $\partial\mathbb{D}$ is replaced by a circle (for the 2D situation) or a sphere (for the 3D situation) with infinite radius.
Using the far-field expressions for $\hat\phib_A$ and $\hat\phib_B$, it thus follows that the boundary integral vanishes when 
$\hat\phib_A$ and $\hat\phib_B$ are both outward propagating. 
This condition for the wave fields in the frequency domain is equivalent with the condition that in the time domain $\phib_A({\bf x},t)$ and $\phib_B({\bf x},t)$
are causal wave fields, radiated by sources in $\mathbb{D}$.
Hence, under these conditions, the second term on the left-hand side of equation (\ref{eq212}) vanishes.
Another consequence of these causality conditions is that $\phib_{A,r}({\bf x},t)=\partial_t\phib_{A,r}({\bf x},t)=0$ for $t\to\infty$
and $\phib_B({\bf x},t)=\partial_t\phib_B({\bf x},t)=0$ for $t\to-\infty$.
Hence, the first term on the left-hand side of equation (\ref{eq212}) vanishes as well.
We use this property in the analysis of the second source-receiver reciprocity relation in section \ref{Sec4b}.

\section{Unified Green's functions}\label{Sec3}

\subsection{Green's function for anisotropic, space- and time-variant materials}\label{Sec3A}

\begin{figure}[h]
\centerline{\hspace{7cm}\epsfxsize=15 cm \epsfbox{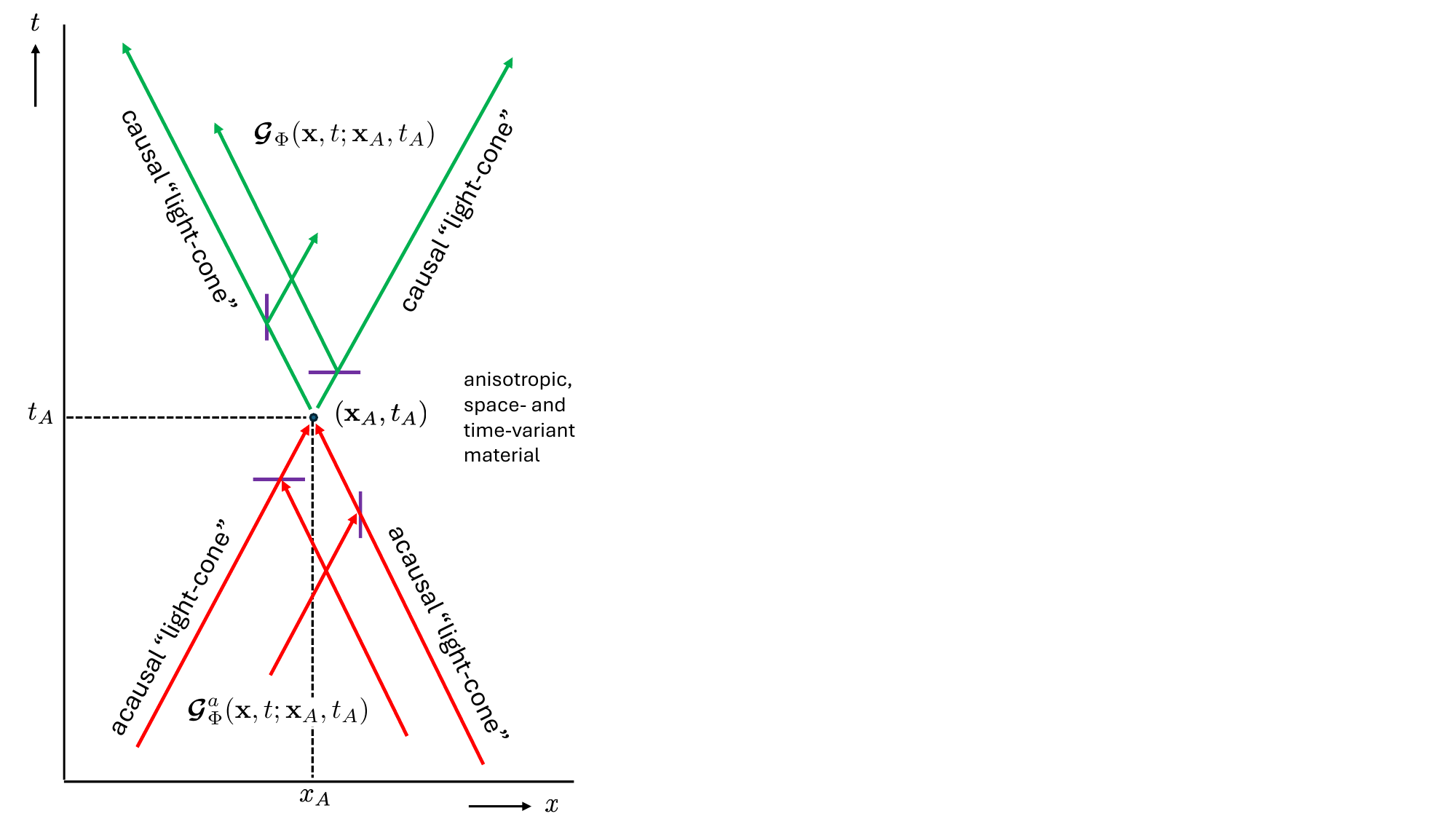}}
\caption{Schematic representation of the causal Green's function $\G_\Phi({\bf x},t;{\bf x}_A,t_A)$ (the green rays), the 
acausal Green's function $\G_\Phi^a({\bf x},t;{\bf x}_A,t_A)$ (the red rays), and the homogeneous
Green's function $\G_\Phi^h({\bf x},t;{\bf x}_A,t_A)=\G_\Phi({\bf x},t;{\bf x}_A,t_A)-\G_\Phi^a({\bf x},t;{\bf x}_A,t_A)$ 
(the combination of the green and red rays), in a 2D cross-section $(x,t)$ of 4D space-time $({\bf x},t)$. 
The purple vertical and horizontal line pieces symbolize space- and time-interfaces, respectively.}
\label{Figure1}
\end{figure}

Consider wave equation (\ref{eq911}) for an anisotropic, space- and time-variant material, 
 with the source potential $\chib$ set to zero. Hence
\begin{eqnarray}
\L\phib({\bf x},t)={\bf a}({\bf x},t),\label{eq1101b}
\end{eqnarray}
with $\L$ defined in equation (\ref{eq912}), with material parameters $\alphab({\bf x},t)$ and $\betab({\bf x},t)$.
For this general class of materials, we introduce the Green's function $\G_\Phi({\bf x},t;{\bf x}_A,t_A)$ 
as the response to an impulsive unit point source at $({\bf x},t)=({\bf x}_A,t_A)$, observed by receivers for wave-field quantity $\phib$ at variable $({\bf x},t)$.
Hence, in equation (\ref{eq1101b}) we make the following replacements
\begin{eqnarray}
{\bf a}({\bf x},t)& \to & \delta({\bf x}-{\bf x}_A)\delta(t-t_A){\bf I},\label{eq632}\\
\phib({\bf x},t) & \to & \G_\Phi({\bf x},t;{\bf x}_A,t_A),\label{eq631}
\end{eqnarray}
which yields
\begin{eqnarray}
\L\G_\Phi({\bf x},t;{\bf x}_A,t_A)=\delta({\bf x}-{\bf x}_A)\delta(t-t_A){\bf I}.\label{eq15}
\end{eqnarray}
For the wave phenomena in columns I -- IV of Table \ref{table1}, ${\cal G}_\Phi({\bf x},t;{\bf x}_A,t_A)$ is a scalar function, whereas for the 3D-EM waves in column V  it is a $3\times 3$ matrix.
Similarly, ${\bf I}$ is a scalar unit (i.e, ${\bf I}=1$) for columns I -- IV, or a $3\times 3$ identity matrix for column V. 
Because the impulsive source acts at $t=t_A$, its response is non-zero only for $t\ge t_A$. This is formalized by
the following causality condition for the Green's function: 
\begin{eqnarray}
\G_\Phi({\bf x},t;{\bf x}_A,t_A)={\bf O},\quad\mbox{for}\quad t<t_A,\label{eqWEGcausal}
\end{eqnarray}
where ${\bf O}$ is a scalar zero (i.e, ${\bf O}=0$) for columns I -- IV, or a $3\times 3$ zero matrix for column V.
For the 3D-EM waves in column V, we partition $\G_\Phi({\bf x},t;{\bf x}_A,t_A)$ as follows:
\begin{eqnarray}
\G_\Phi({\bf x},t;{\bf x}_A,t_A)=
\begin{pmatrix}
{\cal G}_{\Phi,11} & {\cal G}_{\Phi,12} & {\cal G}_{\Phi,13}\\
{\cal G}_{\Phi,21} & {\cal G}_{\Phi,22} & {\cal G}_{\Phi,23}\\
{\cal G}_{\Phi,31} & {\cal G}_{\Phi,32} & {\cal G}_{\Phi,33}
\end{pmatrix}({\bf x},t;{\bf x}_A,t_A).\label{eqGcausal}
\end{eqnarray}
Each column of $\G_\Phi({\bf x},t;{\bf x}_A,t_A)$ (with running first subscript and fixed second subscript)
stands for a wave-field vector $\phib({\bf x},t)$ in response to one specific unit source vector at $({\bf x}_A,t_A)$
(the corresponding column of ${\bf I}$, indicated by the fixed second subscript).
In other words, the first subscripts $1$, $2$ and $3$ in equation (\ref{eqGcausal}) refer to the components of the $\phib$-field at $({\bf x},t)$, whereas the second subscripts
refer to the components of the ${\bf a}$-type source at $({\bf x}_A,t_A)$. 
Figure \ref{Figure1} contains a schematic representation of $\G_\Phi({\bf x},t;{\bf x}_A,t_A)$ in a 2D cross-section $(x,t)$ of 4D space-time $({\bf x},t)$. 
The green upward pointing rays illustrate the Green's function, radiated by the source at $({\bf x}_A,t_A)$. The outer green rays represent the direct waves and 
form a causal ``light-cone''. All scattering occurs inside this cone.

The wave equation for the Green's function (equation (\ref{eq15})), allows a second, non-physical, solution $\G_\Phi^a({\bf x},t;{\bf x}_A,t_A)$, which is non-zero only for $t\le t_A$.
We call this the  acausal Green's function, and we formulate the acausality condition as
\begin{eqnarray}
\G_\Phi^a({\bf x},t;{\bf x}_A,t_A)={\bf O},\quad\mbox{for}\quad t>t_A.\label{eqWEGacausal}
\end{eqnarray}
This acausal Green's function can be interpreted as a wave field, which propagates (for increasing $t$) through the space- and time-variant material, 
towards the singularity at 
$({\bf x},t)=({\bf x}_A,t_A)$, after which it vanishes. Hence, in this case, the singularity on the right-hand side of equation (\ref{eq15}) acts as a sink. 
For the 3D-EM waves in column V of Table \ref{table1}, the acausal Green's function is partitioned in the same way as the 
causal Green's function in equation (\ref{eqGcausal}). 
The acausal Green's function $\G_\Phi^a({\bf x},t;{\bf x}_A,t_A)$ is illustrated by the red upward pointing rays  in Figure \ref{Figure1},
which converge to the sink at $({\bf x}_A,t_A)$.
The outer red rays represent the direct waves and form an acausal ``light-cone''. All scattering occurs inside this cone.

Whereas in stationary, space-variant materials, 
the acausal Green's function is simply the time-reversal of the causal Green's function (shifted by 2$t_A$),
this property does not hold in a time-variant material. 
The parameters $\alphab({\bf x},t)$ and $\betab({\bf x},t)$ for $t\le t_A$ are, in general, unrelated to those for $t\ge t_A$.
Consequently, the acausal Green's function $\G_\Phi^a({\bf x},t;{\bf x}_A,t_A)$ propagates through another material than the causal
Green's function  $\G_\Phi({\bf x},t;{\bf x}_A,t_A)$. Hence, in time-variant materials, the causal and acausal Green's functions are, in general, unrelated. 
However, when we choose the source and sink of the causal and acausal Green's functions at different time instants (instead of both at $t_A$), we can obtain
a situation where both the causal and the acausal Green's function propagate through the same material.
In section \ref{Sec4a} we derive a relation between causal and acausal Green's functions for such a situation. 

Analogous to references \cite{Porter70JOSA, Oristaglio89IP}, which define a homogeneous Green's function for stationary, space-variant materials,
we define the homogeneous Green's function $\G_\Phi^h({\bf x},t;{\bf x}_A,t_A)$ for a space- and time-variant material as the difference 
of the causal and acausal Green's functions, according to
\begin{eqnarray}
\G_\Phi^h({\bf x},t;{\bf x}_A,t_A)=\G_\Phi({\bf x},t;{\bf x}_A,t_A)-\G_\Phi^a({\bf x},t;{\bf x}_A,t_A).\label{eq17}
\end{eqnarray}
The causal and acausal Green's functions both obey wave equation (\ref{eq15}), with the same singularity on the right-hand side.
Hence, the homogeneous Green's function also obeys this wave equation, but with the singularities cancelled:
\begin{eqnarray}
\L\G_\Phi^h({\bf x},t;{\bf x}_A,t_A)={\bf O}.\label{eq15h}
\end{eqnarray}
This is a homogeneous differential equation (because of the absence of a singularity on the right-hand side), 
which explains the name ``homogeneous Green's function'' for its solution. The homogeneous Green's function 
is illustrated by the combination of the green and red rays  in Figure \ref{Figure1}.

\subsection{Green's function for anisotropic, stationary, space-variant materials}\label{Sec3B}

Consider wave equation (\ref{eq810}) for an anisotropic,  stationary, space-variant material, with source function ${\bf b}$ set to zero, hence
\begin{eqnarray}
\L{\bf P}({\bf x},t)=\partial_t{\bf a}({\bf x},t),\label{eq1101}
\end{eqnarray}
with $\L$ defined in equation (\ref{eq912}), this time with material parameters $\alphab({\bf x})$ and $\betab({\bf x})$.
For this class of materials, we introduce the Green's function $\G_P({\bf x},t;{\bf x}_A,t_A)$ 
as the response to an impulsive unit point source at $({\bf x},t)=({\bf x}_A,t_A)$, observed by receivers for wave-field quantity ${\bf P}$ at $({\bf x},t)$.
Hence, in equation (\ref{eq1101}) we make the following replacements
\begin{eqnarray}
\partial_t{\bf a}({\bf x},t)& \to & \delta({\bf x}-{\bf x}_A)\delta(t-t_A){\bf I},\label{eq641}\\
{\bf P}({\bf x},t) & \to & \G_P({\bf x},t;{\bf x}_A,t_A),\label{eq640}
\end{eqnarray}
which yields
\begin{eqnarray}
\L\G_P({\bf x},t;{\bf x}_A,t_A)=\delta({\bf x}-{\bf x}_A)\delta(t-t_A){\bf I},\label{eq1115}
\end{eqnarray}
with causality condition $\G_P({\bf x},t;{\bf x}_A,t_A)={\bf O}$ for $t<t_A$.
Note that $\G_P({\bf x},t;{\bf x}_A,t_A)$ obeys the same wave equation and the same causality condition as $\G_\Phi({\bf x},t;{\bf x}_A,t_A)$ in equation (\ref{eq15}),
applied to this class of materials.
Hence, for an anisotropic, stationary, space-variant material we have
\begin{eqnarray}
\G_\Phi({\bf x},t;{\bf x}_A,t_A)=\G_P({\bf x},t;{\bf x}_A,t_A).\label{eq643}
\end{eqnarray}
The observed wave-field quantities at $({\bf x},t)$ in equation (\ref{eq643}) are $\phib$ and ${\bf P}$, respectively (equations (\ref{eq631}) and (\ref{eq640})),
which are mutually related via ${\bf P}=\partial_t\phib$ (equation (\ref{eq905})).
The sources at $({\bf x}_A,t_A)$ are unit impulsive versions of ${\bf a}$ and $\partial_t{\bf a}$, respectively (equations (\ref{eq632}) and (\ref{eq641})).
The different definitions of the sources at $({\bf x}_A,t_A)$ compensate for the different observed wave-field quantities at $({\bf x},t)$ in equation (\ref{eq643}).

We introduce the acausal Green's function $\G_P^a({\bf x},t;{\bf x}_A,t_A)$ as the solution of equation (\ref{eq1115}), with acausality condition 
$\G_P^a({\bf x},t;{\bf x}_A,t_A)={\bf O}$ for $t>t_A$, and we define 
the homogeneous Green's function $\G_P^h({\bf x},t;{\bf x}_A,t_A)$ as the difference of the causal and acausal Green's functions.

Because we consider a stationary material, the Green's function is time-shift invariant, hence
\begin{eqnarray}
\G_P({\bf x},t;{\bf x}_A,t_A)=\G_P({\bf x},t-t_A;{\bf x}_A,0),\label{eq545}
\end{eqnarray}
and similar expressions for the acausal and homogeneous Green's functions. 
Because wave equation (\ref{eq1115}) is symmetric in time, the acausal Green's fuctions is simply the time-reversal of the causal Green's function, hence
\begin{eqnarray}
\G_P^a({\bf x},t;{\bf x}_A,0)&=&\G_P({\bf x},-t;{\bf x}_A,0),\label{eq546}\\
\G_P^h({\bf x},t;{\bf x}_A,0)&=&-\G_P^h({\bf x},-t;{\bf x}_A,0).\label{eq547}
\end{eqnarray}
Last, but not least, the following source-receiver 
reciprocity relation holds for the Green's function in a stationary, space-variant material \cite{Morse53Book, Hoop95Book}
\begin{eqnarray}
\G_P({\bf x}_B,t;{\bf x}_A,0)=\{\G_P({\bf x}_A,t;{\bf x}_B,0)\}^t,\label{eq548}
\end{eqnarray}
and similar expressions for the acausal and homogeneous Green's functions. 
For the scalar wave phenomena in columns I -- IV of Table \ref{table1}, the Green's function is a scalar function, which implies that the transposition sign in equation
(\ref{eq548}) is obsolete. Hence, for this situation, equation (\ref{eq548}) states that 
the response to a source at position ${\bf x}_A$, observed by a receiver at ${\bf x}_B$, 
is identical to the response to a source at position ${\bf x}_B$, observed by a receiver at ${\bf x}_A$.
Hence, the response remains the same when the positions  ${\bf x}_A$ and ${\bf x}_B$ of the source and receiver are interchanged.
For the 3D-EM waves in column V of Table \ref{table1}, we obtain for the elements of the Green's function (partitioned as in equation (\ref{eqGcausal}))
\begin{eqnarray}
{\cal G}_{P,ij}({\bf x}_B,t;{\bf x}_A,0)={\cal G}_{P,ji}({\bf x}_A,t;{\bf x}_B,0),\label{eq549}
\end{eqnarray}
where subscripts $i$ and $j$ can take the values 1, 2 and 3. Hence, the response remains the same when, in addition to interchanging the source and receiver 
positions, the components of the source and receiver are interchanged as well.

In section \ref{Sec4} we derive general source-receiver reciprocity relations for the Green's function $\G_\Phi({\bf x},t;{\bf x}_A,t_A)$ in an anisotropic, 
space- and time-variant material.
We use the relation between $\G_\Phi({\bf x},t;{\bf x}_A,t_A)$ and $\G_P({\bf x},t;{\bf x}_A,t_A)$ (equation (\ref{eq643})) 
for an anisotropic, stationary, space-variant material,
to confirm consistency of the general source-receiver reciprocity relations with
source-receiver reciprocity in an anisotropic, stationary, space-variant material. 

\subsection{Green's function for isotropic, homogeneous, time-variant materials}\label{Sec3C}

In this section we discuss the scalar and vectorial wave phenomena separately.
First, consider wave equation (\ref{eq813b}) for the wave phenomena in columns I -- IV of Table \ref{table1} 
in an isotropic, homogeneous, time-variant material, with source function $b_{\rm d}$ set to zero, hence
\begin{eqnarray}
{\cal L} V_{\rm d}({\bf x},t)=-\nabl\cdot\nabl a({\bf x},t),\label{eq1101V}
\end{eqnarray}
with ${\cal L}$ defined in equation (\ref{eq912}), this time with scalar material parameters $\alpha(t)$ and $\beta(t)$.
For this class of materials, we introduce the Green's function ${\cal G}_V({\bf x},t;{\bf x}_A,t_A)$ 
as the response to an impulsive unit point source at $({\bf x},t)=({\bf x}_A,t_A)$, observed by receivers for wave-field quantity $V_{\rm d}$ at $({\bf x},t)$.
Hence, in equation (\ref{eq1101V}) we make the following replacements
\begin{eqnarray}
-\nabl\cdot\nabl a({\bf x},t)& \to & \delta({\bf x}-{\bf x}_A)\delta(t-t_A),\label{eq641V}\\
V_{\rm d}({\bf x},t) & \to & {\cal G}_V({\bf x},t;{\bf x}_A,t_A),\label{eq640V}
\end{eqnarray}
which yields
\begin{eqnarray}
{\cal L}{\cal G}_V({\bf x},t;{\bf x}_A,t_A)=\delta({\bf x}-{\bf x}_A)\delta(t-t_A),\label{eq1115V}
\end{eqnarray}
with causality condition ${\cal G}_V({\bf x},t;{\bf x}_A,t_A)=0$ for $t<t_A$.
Note that ${\cal G}_V({\bf x},t;{\bf x}_A,t_A)$ obeys the same wave equation and the same causality condition as ${\cal G}_\Phi({\bf x},t;{\bf x}_A,t_A)$ in equation (\ref{eq15}),
applied to this class of materials.
Hence, for an isotropic, homogeneous, time-variant material we have
\begin{eqnarray}
{\cal G}_\Phi({\bf x},t;{\bf x}_A,t_A)={\cal G}_V({\bf x},t;{\bf x}_A,t_A).\label{eq643V}
\end{eqnarray}
The observed wave-field quantities at $({\bf x},t)$ in equation (\ref{eq643V}) are $\Phi$ and $V_{\rm d}$, respectively (equations (\ref{eq631}) and (\ref{eq640V})),
which are mutually related via $V_{\rm d}=-\nabl\cdot\nabl\Phi$ (equations (\ref{eq717}) and (\ref{eq906b})).
The sources at $({\bf x}_A,t_A)$ are unit impulsive versions of $a$ and $-\nabl\cdot\nabl a$, respectively (equations (\ref{eq632}) and (\ref{eq641V})).
The different definitions of the sources at $({\bf x}_A,t_A)$ compensate for the different observed wave-field quantities at $({\bf x},t)$ in equation (\ref{eq643V}).

Next, consider wave equation (\ref{eq813}) for the 3D-EM waves in column V of Table \ref{table1} 
in an isotropic, homogeneous, time-variant material, with source function ${\bf b}$ set to zero, hence
\begin{eqnarray}
\L{\bf V}({\bf x},t)=-\nabl\times{\bf a}({\bf x},t),\label{eq1101VV}
\end{eqnarray}
with $\L$ defined  in equation (\ref{eq912}), with scalar material parameters $\alpha(t)$ and $\beta(t)$. For the Green's function we make the 
following replacements
\begin{eqnarray}
-\nabl\times{\bf a}({\bf x},t)& \to & \delta({\bf x}-{\bf x}_A)\delta(t-t_A){\bf I},\label{eq641VV}\\
{\bf V}({\bf x},t) & \to & \G_V({\bf x},t;{\bf x}_A,t_A),\label{eq640VV}
\end{eqnarray}
which yields the matrix version of wave equation (\ref{eq1115V}), with the same causality condition. Hence, the matrix version of 
equation (\ref{eq643V}) holds for this situation, i.e.,
\begin{eqnarray}
\G_\Phi({\bf x},t;{\bf x}_A,t_A)=\G_V({\bf x},t;{\bf x}_A,t_A).\label{eq643VV}
\end{eqnarray}
The observed wave-field quantities at $({\bf x},t)$ in equation (\ref{eq643VV}) are $\phib$ and ${\bf V}$, respectively (equations (\ref{eq631}) and (\ref{eq640VV})),
which are mutually related via ${\bf V}=-\nabl\times\phib$ (equation (\ref{eq906b})).
The sources at $({\bf x}_A,t_A)$ are unit impulsive versions of ${\bf a}$ and $-\nabl\times{\bf a}$, respectively (equations (\ref{eq632}) and (\ref{eq641VV})).
The different definitions of the sources at $({\bf x}_A,t_A)$ compensate for the different observed wave-field quantities at $({\bf x},t)$ in equation (\ref{eq643VV}).

For all wave phenomena in Table \ref{table1}, we introduce the acausal Green's function $\G_V^a({\bf x},t;{\bf x}_A,t_A)$ 
as the solution of equation (\ref{eq1115V}), with acausality condition 
$\G_V^a({\bf x},t;{\bf x}_A,t_A)={\bf O}$ for $t>t_A$, and we define 
the homogeneous Green's function $\G_V^h({\bf x},t;{\bf x}_A,t_A)$ as the difference of the causal and acausal Green's functions.

Because we consider a homogeneous material, the Green's function is space-shift invariant, hence
\begin{eqnarray}
\G_V({\bf x},t;{\bf x}_A,t_A)=\G_V({\bf x}-{\bf x}_A,t;{\bf 0},t_A),\label{eq458}
\end{eqnarray}
and similar expressions for the acausal and homogeneous Green's functions. 
Here ${\bf 0}$ is a $2\times 1$ zero vector for the 2D situations in columns I -- III in Table \ref{table1}, 
or a $3\times 1$ zero vector for the 3D situations in columns IV and V.

The Green's functions obey the following reciprocity relations
\begin{eqnarray}
\G_V^a({\bf x},t_B;{\bf 0},t_A)&=&\{\G_V({\bf x},t_A;{\bf 0},t_B)\}^t,\label{eq459}\\
\G_V^h({\bf x},t_B;{\bf 0},t_A)&=&-\{\G_V^h({\bf x},t_A;{\bf 0},t_B)\}^t.\label{eq460}
\end{eqnarray}
For the scalar wave phenomena in columns I -- IV of Table \ref{table1}, this follows from a similar derivation as in reference \cite{Wapenaar2025RS}.
For the 3D-EM waves in column V of Table \ref{table1}, this follows from reference \cite{Wapenaar2026PIER}, after 
interchanging $\{{\bf E},{\bf D},{\bf J}^{\rm e},\varepsilon,\nabl\times\}$ with $\{{\bf H},{\bf B},{\bf J}^{\rm m},\mu,-\nabl\times\}$ throughout this reference.

Equation (\ref{eq459}) states that the acausal response related to a sink at time instant $t_A$, observed by a receiver at $t_B$,  is identical to
the transposed causal response to a source at time instant $t_B$, observed by a receiver at $t_A$. 
This interpretation holds under the assumption that $t_A > t_B$. For $t_A<t_B$, equation (\ref{eq459})
reduces to the trivial relation ${\bf O}={\bf O}$ due to the causality condition for $\G_V$ and the acausality condition for $\G_V^a$.
Equation (\ref{eq460}) is non-trivial for all $t_A$ and $t_B$.
Note that equation (\ref{eq459}) can be seen as the  counterpart for an isotropic, homogeneous, time-variant material, of equation (\ref{eq548})
for an anisotropic, stationary, space-variant material. For convenience we call equation (\ref{eq459}) a source-receiver reciprocity relation,
despite the fact that $t_A$ in the acausal Green's function on the left-hand side is actually the time instant of a sink.

In section \ref{Sec4} we derive general source-receiver reciprocity relations for the Green's function $\G_\Phi({\bf x},t;{\bf x}_A,t_A)$ in an
anisotropic, space- and time-variant material.
We use the relation between $\G_\Phi({\bf x},t;{\bf x}_A,t_A)$ and $\G_V({\bf x},t;{\bf x}_A,t_A)$ (equation (\ref{eq643VV})) 
for an isotropic, homogeneous, time-variant material,
to confirm consistency of the general  source-receiver reciprocity relations with
source-receiver reciprocity in an isotropic, homogeneous, time-variant material. 

\section{Source-receiver reciprocity in anisotropic, space- and time-variant materials}\label{Sec4}

\subsection{First source-receiver reciprocity relation}\label{Sec4a}
\begin{figure}[h]
\centerline{\hspace{7cm}\epsfxsize=15 cm \epsfbox{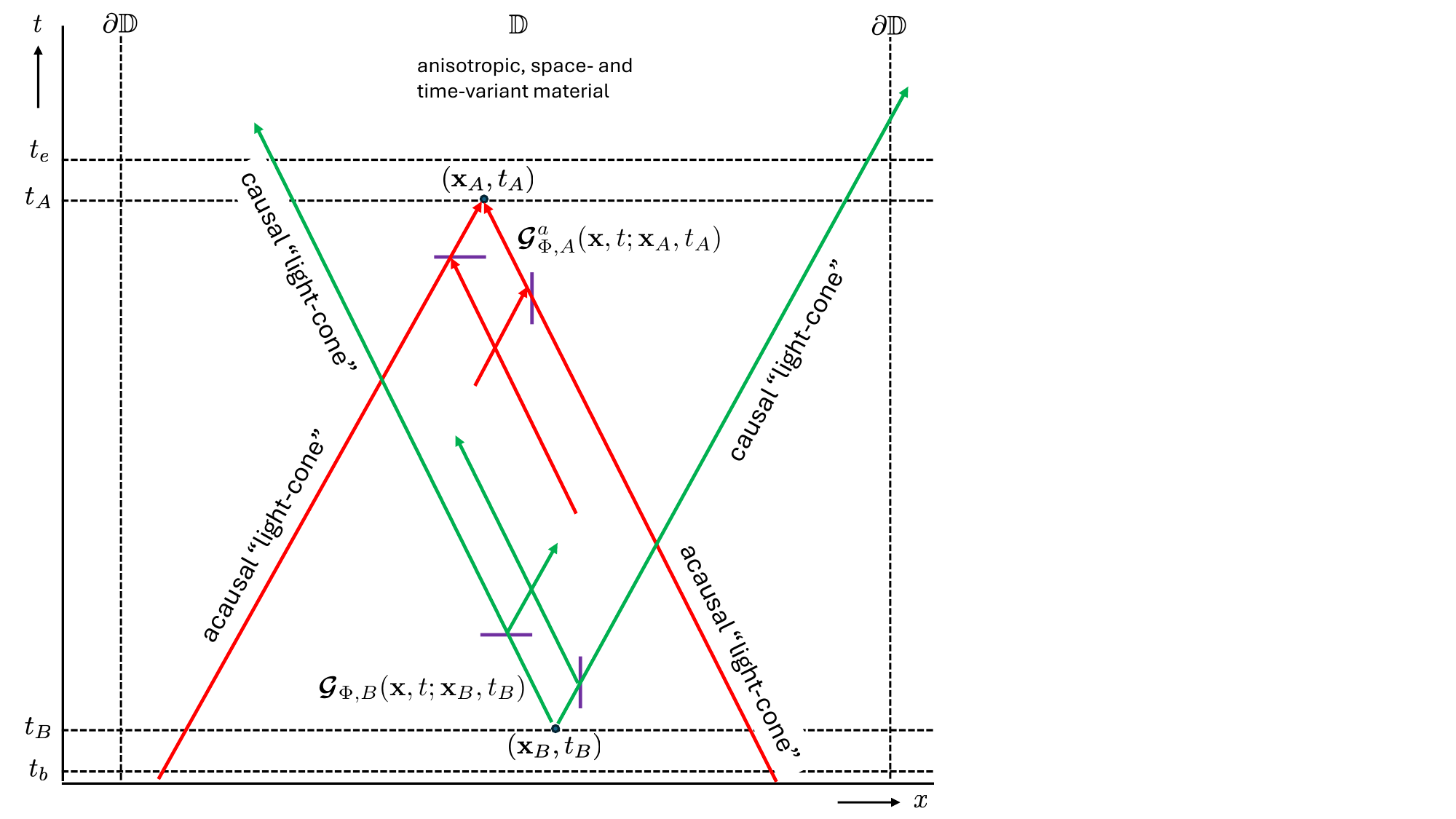}}
\caption{Schematic representation of the 
acausal Green's function $\G_{\Phi,A}^a({\bf x},t;{\bf x}_A,t_A)$ (the red rays), 
and the causal Green's function $\G_{\Phi,B}({\bf x},t;{\bf x}_B,t_B)$ (the green rays), 
in a 2D cross-section $(x,t)$ of 4D space-time $({\bf x},t)$. The sink at $({\bf x}_A,t_A)$ of the acausal Green's function
lies within the light-cone of the causal Green's function (the outer green rays). Between $t_b$ and $t_e$, the boundary $\partial\mathbb{D}$ is situated outside
the acausal and causal light-cones. Hence, between $t_b$ and $t_e$ the Green's functions $\G_{\Phi,A}^a({\bf x},t;{\bf x}_A,t_A)$ and $\G_{\Phi,B}({\bf x},t;{\bf x}_B,t_B)$
are zero at $\partial\mathbb{D}$.}
\label{Figure2}
\end{figure}

We use the global correlation-type reciprocity theorem for anisotropic, space- and time-variant materials (equation (\ref{eq347})), as the starting point for deriving
a source-receiver reciprocity relation for this class of materials.
Similar as in references \cite{Wapenaar2025RS, Wapenaar2026PIER}, we seek a relation between an acausal and a causal Green's function.
To this end, for state $A$ we choose a unit sink at $({\bf x},t)=({\bf x}_A,t_A)$, defined as
\begin{eqnarray}
{\bf a}_A({\bf x},t)& = & \delta({\bf x}-{\bf x}_A)\delta(t-t_A){\bf e}_j.\label{eq632reca}
\end{eqnarray}
For the wave phenomena in columns I -- IV of Table \ref{table1}, ${\bf e}_j=1$, hence, ${\bf a}_A({\bf x},t)$ is a scalar.
For the 3D-EM waves in column V, $j$ can the values 1, 2 and 3, and ${\bf e}_1=(1,0,0)^t$, ${\bf e}_2=(0,1,0)^t$ and ${\bf e}_3=(0,0,1)^t$. 
The wave-field quantity in state $A$, $\phib_A({\bf x},t)$, is defined as
\begin{eqnarray}
\phib_A({\bf x},t) & = & \G_{\Phi,A}^a({\bf x},t;{\bf x}_A,t_A){\bf e}_j,\label{eq631reca}
\end{eqnarray}
which is the acausal Green's function, propagating (for increasing $t$) through the space- and time-variant material in state $A$, towards the 
unit sink at $({\bf x}_A,t_A)$, where it is absorbed. For the wave phenomena in columns I -- IV it is a scalar function, whereas for
the 3D-EM waves in column V it is a $3 \times 1$ vector function. It obeys the acausality condition 
\begin{eqnarray}
\G_{\Phi,A}^a({\bf x},t;{\bf x}_A,t_A){\bf e}_j={\bf 0},\quad\mbox{for}\quad t>t_A,\label{eqWEGacausalreca}
\end{eqnarray}
with ${\bf 0}$ a scalar zero or a $3 \times 1$ zero vector. 
Figure \ref{Figure2} contains a schematic representation of the acausal Green's function 
$\G_{\Phi,A}^a({\bf x},t;{\bf x}_A,t_A)$, illustrated by the red upward-pointing rays, in a 2D cross-section $(x,t)$ of 4D space-time $({\bf x},t)$. 

\begin{figure}[h]
\centerline{\hspace{7cm}\epsfxsize=15 cm \epsfbox{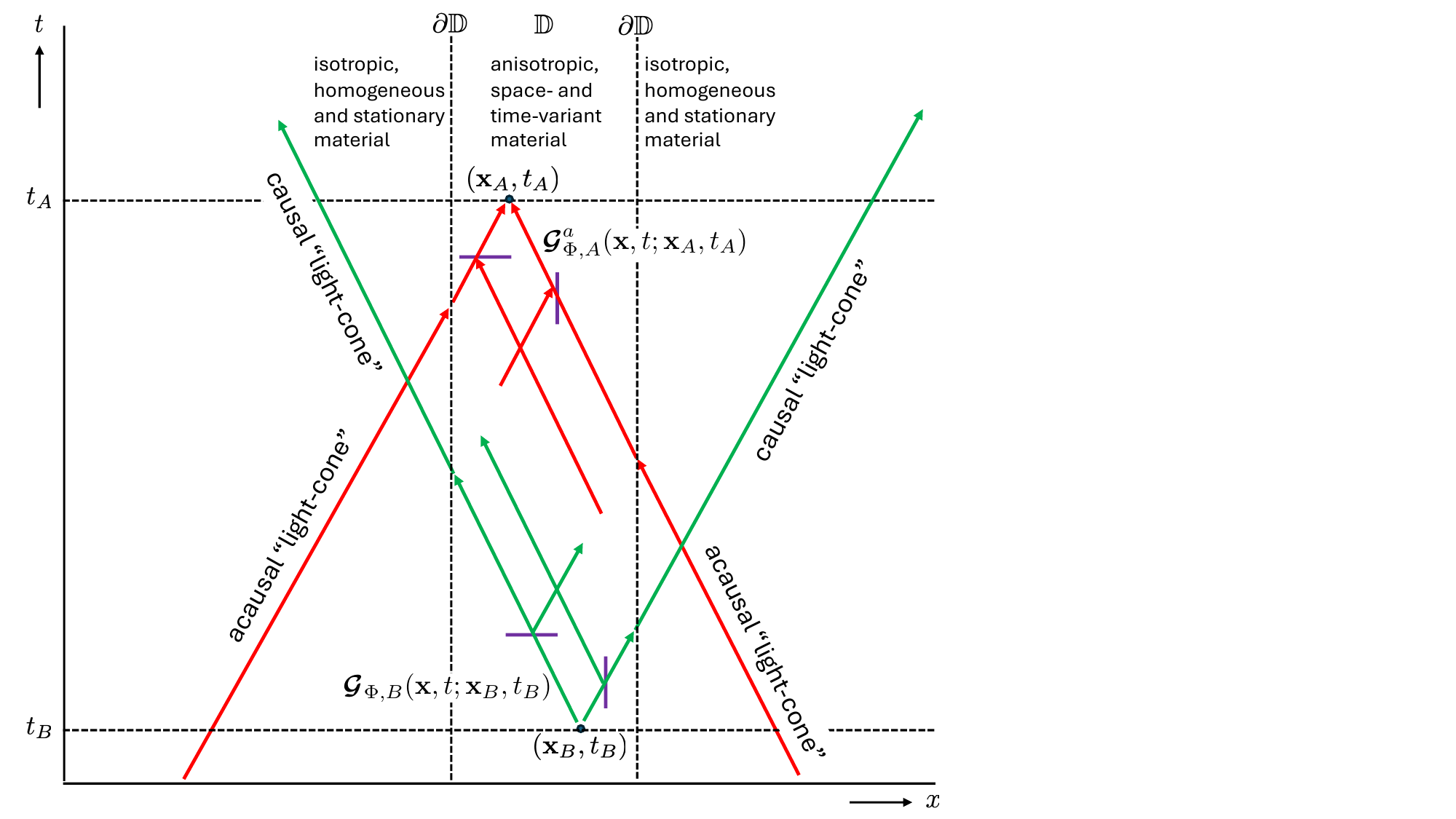}}
\caption{As Figure \ref{Figure2}, but here the boundary $\partial\mathbb{D}$ is  situated inside
the acausal and causal light-cones. The acausal Green's function $\G_{\Phi,A}^a({\bf x},t;{\bf x}_A,t_A)$ propagates inward at $\partial\mathbb{D}$
and the causal Green's function $\G_{\Phi,B}({\bf x},t;{\bf x}_B,t_B)$ propagates outward at $\partial\mathbb{D}$.}
\label{Figure3}
\end{figure}

For state $B$ we choose a unit source at $({\bf x},t)=({\bf x}_B,t_B)$, defined as
\begin{eqnarray}
{\bf a}_B({\bf x},t)& = & \delta({\bf x}-{\bf x}_B)\delta(t-t_B){\bf e}_i.\label{eq632recb}
\end{eqnarray}
Accordingly, the wave-field quantity in state $B$, $\phib_B({\bf x},t)$, is defined as
\begin{eqnarray}
\phib_B({\bf x},t) & = & \G_{\Phi,B}({\bf x},t;{\bf x}_B,t_B){\bf e}_i,\label{eq631recb}
\end{eqnarray}
which is the causal Green's function, in response to the unit source $({\bf x}_B,t_B)$,
propagating through the space- and time-variant material in state $B$.
It obeys the causality condition 
\begin{eqnarray}
\G_{\Phi,B}({\bf x},t;{\bf x}_B,t_B){\bf e}_i={\bf 0},\quad\mbox{for}\quad t<t_B.\label{eqWEGcausalrecb}
\end{eqnarray}
The causal Green's function $\G_{\Phi,B}({\bf x},t;{\bf x}_B,t_B)$ is illustrated by the green upward pointing rays  in Figure \ref{Figure2}.

The reciprocity theorem of equation (\ref{eq347}) is applied to a time interval $t_b<t_B<t_A<t_e$ and a spatial domain
$\mathbb{D}$, enclosed by a boundary $\partial\mathbb{D}$, with outward pointing normal vector ${\bf n}$. 
A cross-section of the boundary $\partial\mathbb{D}$ is illustrated by the vertical dashed lines in Figure \ref{Figure2}. 
The region between these lines is a cross-section of the spatial domain $\mathbb{D}$.
We choose the positions of the sink, ${\bf x}_A$, and of the source, ${\bf x}_B$, both in $\mathbb{D}$.
Furthermore, in $\mathbb{D}$ we choose identical anisotropic, space- and time variant material parameters in the two states, hence
\begin{eqnarray}
\alphab_A({\bf x},t) &=& \alphab_B({\bf x},t),\label{eq635recab}\\
\betab_A({\bf x},t) &=& \betab_B({\bf x},t).\label{eq636recab}
\end{eqnarray}
Since the material parameters are the same in both states, from here onward we drop the subscripts $A$ and $B$ from the Green's functions.

We evaluate the reciprocity theorem of equation (\ref{eq347}). 
On account of equations (\ref{eq635recab}) and (\ref{eq636recab}), the second term on the right-hand side of equation (\ref{eq347}) vanishes.
The first term on the left-hand side vanishes as well, because the acausal Green's function $\G_\Phi^a({\bf x},t;{\bf x}_A,t_A)$ equals zero at $t=t_e>t_A$
and the causal Green's function $\G_\Phi({\bf x},t;{\bf x}_B,t_B)$ equals zero at $t=t_b<t_B$.
We consider two situations for which the second term on the left-hand side of equation (\ref{eq347}) vanishes.
\begin{itemize}
\item When $\partial\mathbb{D}$ is chosen such that, between $t_b$ and $t_e$,
it is situated outside the light-cones of the acausal Green's function $\G_\Phi^a({\bf x},t;{\bf x}_A,t_A)$
and the causal Green's function $\G_\Phi({\bf x},t;{\bf x}_B,t_B)$, then  ${\bf K}_x({\bf x},t)$ vanishes on $\partial\mathbb{D}$. 
This is the situation illustrated in Figure \ref{Figure2}.
\item When the previous situation does not apply, then
at and outside $\partial\mathbb{D}$ we choose identical isotropic, homogeneous and stationary material parameters in the two states. Hence,
$\alphab_A({\bf x},t)=\alphab_B({\bf x},t)=\alpha_0{\bf I}$ and $\betab_A({\bf x},t)=\betab_B({\bf x},t)=\beta_0{\bf I}$ at and outside $\partial\mathbb{D}$. 
Then the acausal Green's function $\G_\Phi^a({\bf x},t;{\bf x}_A,t_A)$ propagates inward at $\partial\mathbb{D}$,
whereas the causal Green's function $\G_\Phi({\bf x},t;{\bf x}_B,t_B)$ propagates outward at $\partial\mathbb{D}$.
This situation is illustrated in Figure \ref{Figure3}.
According to the analysis below equation (\ref{eq351}), for this situation the second term on the left-hand side of equation (\ref{eq347}) vanishes.
\end{itemize}
Hence, for either of these situations, we are left with (using $\chib_A=\chib_B={\bf 0}$, such that ${\bf s}_A={\bf a}_A$ and ${\bf s}_B={\bf a}_B$)
\begin{eqnarray}
0&=&\int_{t_b}^{t_e}{\rm d}t\int_{\mathbb{D}} \bigl({\bf a}_B\cdot\phib_A-{\bf a}_A\cdot\phib_B\bigr){\rm d}{\bf x}\nonumber\\
&=&\int_{t_b}^{t_e}{\rm d}t\int_{\mathbb{D}} \Bigl(\delta({\bf x}-{\bf x}_B)\delta(t-t_B){\bf e}_i^t\G_\Phi^a({\bf x},t;{\bf x}_A,t_A){\bf e}_j\nonumber\\
&&\hspace{1.5cm}-\delta({\bf x}-{\bf x}_A)\delta(t-t_A){\bf e}_j^t\G_\Phi({\bf x},t;{\bf x}_B,t_B){\bf e}_i\Bigr){\rm d}{\bf x}.
\end{eqnarray}\label{eq608}
Assuming that the sink at $({\bf x}_A,t_A)$ of the acausal Green's function in state $A$ lies within the light-cone of the causal Green's function in state $B$,
as illustrated in Figures \ref{Figure2} and \ref{Figure3} (and, consequently, the source at $({\bf x}_B,t_B)$ of the causal Green's function lies within the light-cone of the acausal Green's function),
 we obtain
\begin{eqnarray}
{\bf e}_i^t\G_\Phi^a({\bf x}_B,t_B;{\bf x}_A,t_A){\bf e}_j={\bf e}_j^t\G_\Phi({\bf x}_A,t_A;{\bf x}_B,t_B){\bf e}_i,\label{eq609}
\end{eqnarray}
or, because this holds for all combinations of ${\bf e}_i$ and ${\bf e}_j$,
\begin{eqnarray}
\G_\Phi^a({\bf x}_B,t_B;{\bf x}_A,t_A)=\{\G_\Phi({\bf x}_A,t_A;{\bf x}_B,t_B)\}^t.\label{eq610}
\end{eqnarray}
For the situation that the sink at $({\bf x}_A,t_A)$ of the acausal Green's function in state $A$ 
lies outside the light-cone of the causal Green's function in state $B$, this reduces to the trivial
relation ${\bf O}={\bf O}$. 
Equation (\ref{eq610}) states that, for an anisotropic, space- and time-variant material with continuously varying parameters, 
the  acausal response related to a sink at position ${\bf x}_A$ and time instant $t_A$, observed by a receiver at ${\bf x}_B$ and $t_B$,  
is identical to the transposed causal response to a source at position ${\bf x}_B$ and time instant $t_B$, observed by a receiver at ${\bf x}_A$ and $t_A$. 
This is the main result of this paper. It is illustrated with a numerical example in section \ref{Sec6}.
From equation (\ref{eq610}) and the definition of the homogeneous Green's function of equation (\ref{eq17}), we find in addition
\begin{eqnarray}
\G_\Phi^h({\bf x}_B,t_B;{\bf x}_A,t_A)=-\{\G_\Phi^h({\bf x}_A,t_A;{\bf x}_B,t_B)\}^t.\label{eq610h}
\end{eqnarray}

We conclude this section by analyzing the consistency of equation (\ref{eq610}) with two established situations.
\begin{itemize}
\item For the situation of an anisotropic, stationary, space-variant material, both Green's functions in equation (\ref{eq610}) are time-shift invariant, hence, 
equation (\ref{eq610}) can be rewritten as
\begin{eqnarray}
\G_\Phi^a({\bf x}_B,t_B-t_A;{\bf x}_A,0)=\{\G_\Phi({\bf x}_A,t_A-t_B;{\bf x}_B,0)\}^t.\label{eq611}
\end{eqnarray}
Moreover, the acausal Green's function at $t_B-t_A$ equals the time-reversal of the causal Green's function, i.e., the causal Green's function at $t_A-t_B$. 
Using this property on the left-hand side of equation (\ref{eq611}), and subsequently replacing $t_A-t_B$ at both sides by $t$, we  obtain
\begin{eqnarray}
\G_\Phi({\bf x}_B,t;{\bf x}_A,0)=\{\G_\Phi({\bf x}_A,t;{\bf x}_B,0)\}^t.\label{eq612}
\end{eqnarray}
In section \ref{Sec3B} we showed that in an anisotropic, stationary, space-variant material, the Green's function $\G_\Phi$ is identical to the Green's function $\G_P$
(equation (\ref{eq643})). Hence, for this class of materials, equation (\ref{eq612}) is identical to the well established reciprocity relation for $\G_P$, 
formulated by equation (\ref{eq548}).
\item For the situation of an isotropic, homogeneous, time-variant material, the Green's functions in equation (\ref{eq610}) are space-shift invariant, hence,
equation (\ref{eq610}) can be rewritten as
\begin{eqnarray}
\G_\Phi^a({\bf x}_B-{\bf x}_A,t_B;{\bf 0},t_A)=\{\G_\Phi({\bf x}_A-{\bf x}_B,t_A;{\bf 0},t_B)\}^t.\label{eq613}
\end{eqnarray}
Moreover, the Green's function at ${\bf x}_B-{\bf x}_A$ equals its space-reversal, i.e., the Green's function at ${\bf x}_A-{\bf x}_B$.
Using this property on the left-hand side of equation (\ref{eq613}), and subsequently replacing ${\bf x}_A-{\bf x}_B$ at both sides by ${\bf x}$, we obtain
\begin{eqnarray}
\G_\Phi^a({\bf x},t_B;{\bf 0},t_A)=\{\G_\Phi({\bf x},t_A;{\bf 0},t_B)\}^t.\label{eq614}
\end{eqnarray}
In section \ref{Sec3C} we showed that in an isotropic, homogeneous, time-variant material, the Green's function $\G_\Phi$ is identical to the Green's function $\G_V$
(equation (\ref{eq643VV})). Hence, for this class of materials, equation (\ref{eq614}) is identical to the  established reciprocity relation for $\G_V$,
formulated by equation (\ref{eq459}). 
\end{itemize}

\subsection{Second source-receiver reciprocity relation}\label{Sec4b}

We use the global convolution-type reciprocity theorem for anisotropic, space- and time-variant materials (equation (\ref{eq212})), as the starting point for deriving
a second source-receiver reciprocity relation for this class of materials. For state $A$ we choose a unit source at $({\bf x},t)=({\bf x}_A,-t_A)$, defined as
\begin{eqnarray}
{\bf a}_A({\bf x},t)& = & \delta({\bf x}-{\bf x}_A)\delta(t+t_A){\bf e}_j.\label{eq632recbcon}
\end{eqnarray}
Accordingly, the wave-field quantity in state $A$, $\phib_A({\bf x},t)$, is defined as
\begin{eqnarray}
\phib_A({\bf x},t) & = & \G_{\Phi,A}({\bf x},t;{\bf x}_A,-t_A){\bf e}_j,\label{eq631recbcon}
\end{eqnarray}
which is the causal Green's function, 
in response to the unit source at $({\bf x}_A,-t_A)$, propagating through the space- and time-variant material in state $A$. 
It obeys the causality condition 
\begin{eqnarray}
\G_{\Phi,A}({\bf x},t;{\bf x}_A,-t_A){\bf e}_j={\bf 0},\quad\mbox{for}\quad t<-t_A.\label{eqWEGcausalrecbcon}
\end{eqnarray}
In equation (\ref{eq212}), state $A$ consists of a time-reversed wave field $\phib_{A,r}({\bf x},t)=\phib_A({\bf x},-t)$, 
obeying wave equation (\ref{eq203}) with a time-reversed source ${\bf s}_{A,r}({\bf x},t)={\bf s}_A({\bf x},-t)$
and time-reversed material parameters $\alphab_{A,r}({\bf x},t)=\alphab_A({\bf x},-t)$ and $\betab_{A,r}({\bf x},t)=\betab_A({\bf x},-t)$.
Hence, the quantities that we use in equation (\ref{eq212}) in state $A$  are
\begin{eqnarray}
{\bf a}_{A,r}({\bf x},t)& = & \delta({\bf x}-{\bf x}_A)\delta(-t+t_A){\bf e}_j,\label{eq632recbconA}\\
\phib_{A,r}({\bf x},t) & = & \G_{\Phi,A}({\bf x},-t;{\bf x}_A,-t_A){\bf e}_j,\label{eq631recbconA}
\end{eqnarray}
with causality condition
\begin{eqnarray}
\G_{\Phi,A}({\bf x},-t;{\bf x}_A,-t_A){\bf e}_j={\bf 0},\quad\mbox{for}\quad -t<-t_A.\label{eqWEGcausalrecbconA}
\end{eqnarray}
For state $B$ we use again equations (\ref{eq632recb}) -- (\ref{eqWEGcausalrecb}).

The reciprocity theorem of equation (\ref{eq212}) is again applied to a time interval $t_b<t_B<t_A<t_e$ and a spatial domain
$\mathbb{D}$, enclosed by a boundary $\partial\mathbb{D}$, with outward pointing normal vector ${\bf n}$. 
We choose the positions of the two sources, ${\bf x}_A$ and ${\bf x}_B$, both in $\mathbb{D}$.
Furthermore, in $\mathbb{D}$ we choose anisotropic, space- and time variant material parameters in the two states, which are each other's time-reverse, 
hence
\begin{eqnarray}
&&\alphab_{A,r}({\bf x},t)=\alphab_A({\bf x},-t) = \alphab_B({\bf x},t),\label{eq635recabb}\\
&&\betab_{A,r}({\bf x},t)=\betab_A({\bf x},-t) = \betab_B({\bf x},t).\label{eq636recabb}
\end{eqnarray}
Since in $\mathbb{D}$ the material parameters are not the same in both states, we do not drop the subscripts $A$ and $B$ from the Green's functions.

We evaluate the reciprocity theorem of equation (\ref{eq212}). 
On account of equations (\ref{eq635recabb}) and (\ref{eq636recabb}), the second term on the right-hand side of equation (\ref{eq212}) vanishes.
The first term on the left-hand side vanishes as well, because
the time-reversed Green's function $\G_{\Phi,A}({\bf x},-t;{\bf x}_A,-t_A)$ equals zero for $t=t_e>t_A$
and the causal Green's function $\G_{\Phi,B}({\bf x},t;{\bf x}_B,t_B)$  equals zero for $t=t_b<t_B$.
We consider again two situations for which the second term on the left-hand side of equation (\ref{eq212}) vanishes.
\begin{itemize}
\item When $\partial\mathbb{D}$ is chosen such that, between $t_b$ and $t_e$,
it is situated outside the light-cones of the time-reversed Green's function $\G_{\Phi,A}({\bf x},-t;{\bf x}_A,-t_A)$
and the Green's function $\G_{\Phi,B}({\bf x},t;{\bf x}_B,t_B)$, then  ${\bf K}_x^r({\bf x},t)$ vanishes on $\partial\mathbb{D}$. 
\item When the previous situation does not apply, then
at and outside $\partial\mathbb{D}$ we choose identical isotropic, homogeneous and stationary material parameters in the two states.
Hence,
$\alphab_A({\bf x},-t)=\alphab_B({\bf x},t)=\alpha_0{\bf I}$ and $\betab_A({\bf x},-t)=\betab_B({\bf x},t)=\beta_0{\bf I}$
at and outside $\partial\mathbb{D}$. 
Then the Green's functions $\G_{\Phi,A}({\bf x},t;{\bf x}_A,-t_A)$ and $\G_{\Phi,B}({\bf x},t;{\bf x}_B,t_B)$ both propagate outward at $\partial\mathbb{D}$.
According to the analysis below equation (\ref{eq216}), for this situation the second term on the left-hand side of equation (\ref{eq212}) vanishes.
\end{itemize}
Hence, for either of these situations, 
we are left with (using $\chib_{A,r}=\chib_B={\bf 0}$, such that ${\bf s}_{A,r}={\bf a}_{A,r}$ and ${\bf s}_B={\bf a}_B$)
\begin{eqnarray}
0&=&\int_{-\infty}^{\infty}{\rm d}t\int_{\mathbb{D}} \bigl({\bf a}_B\cdot\phib_{A,r}-{\bf a}_{A,r}\cdot\phib_B\bigr){\rm d}{\bf x}\nonumber\\
&=&\int_{-\infty}^{\infty}{\rm d}t\int_{\mathbb{D}} \Bigl(\delta({\bf x}-{\bf x}_B)\delta(t-t_B){\bf e}_i^t\G_{\Phi,A}({\bf x},-t;{\bf x}_A,-t_A){\bf e}_j\nonumber\\
&&\hspace{1.5cm}-\delta({\bf x}-{\bf x}_A)\delta(-t+t_A){\bf e}_j^t\G_{\Phi,B}({\bf x},t;{\bf x}_B,t_B){\bf e}_i\Bigr){\rm d}{\bf x}.
\end{eqnarray}\label{eq608con}
Assuming that the time-reversal of the source at $({\bf x}_A,-t_A)$ of the Green's function in state $A$ 
lies within the light-cone of the  Green's function in state $B$, we obtain
\begin{eqnarray}
{\bf e}_i^t\G_{\Phi,A}({\bf x}_B,-t_B;{\bf x}_A,-t_A){\bf e}_j={\bf e}_j^t\G_{\Phi,B}({\bf x}_A,t_A;{\bf x}_B,t_B){\bf e}_i,\label{eq609con}
\end{eqnarray}
or, because this holds for all combinations of ${\bf e}_i$ and ${\bf e}_j$,
\begin{eqnarray}
\G_{\Phi,A}({\bf x}_B,-t_B;{\bf x}_A,-t_A)=\{\G_{\Phi,B}({\bf x}_A,t_A;{\bf x}_B,t_B)\}^t.\label{eq610con}
\end{eqnarray}
For the situation that the time-reversal of the source at $({\bf x}_A,-t_A)$ of the Green's function in state $A$ 
lies outside the light-cone of the  Green's function in state $B$, this reduces to the trivial relation ${\bf O}={\bf O}$. 

It is interesting to note that equation (\ref{eq610con}) has the same form as the reciprocity relation presented in 1953 in reference \cite[Section 7.3]{Morse53Book},
for the Green's function of the scalar Helmholtz equation for a stationary material 
(of course the transposition sign and the subscripts $\Phi$, $A$ and $B$ of the Green's functions are absent in that reference).
Reference \cite[Section 7.3]{Morse53Book} used this form to explain that, when position and time of the source and receiver are interchanged simultaneously,
causality requires that the times undergo a sign change (because, when $t_A>t_B$, then $-t_B>-t_A$).
In its present form, equation (\ref{eq610con}) states that, for an anisotropic, space- and time-variant material with continuously varying parameters, 
the response related to a source at position ${\bf x}_A$ and time instant $-t_A$, observed by a receiver at ${\bf x}_B$ and $-t_B$,  
is identical to the transposed response to a source at position ${\bf x}_B$ and time instant $t_B$, observed by a receiver at ${\bf x}_A$ and $t_A$,
assuming that the material parameters for both responses are time-reversed versions of each other (equations (\ref{eq635recabb}) and (\ref{eq636recabb})).

Because the right-hand side of equation (\ref{eq610con}) is equal to that in equation (\ref{eq610}), 
the left-hand sides of these equations are equal as well, hence
\begin{eqnarray}
\G_{\Phi,A}({\bf x}_B,-t_B;{\bf x}_A,-t_A)=\G_{\Phi,B}^a({\bf x}_B,t_B;{\bf x}_A,t_A).\label{eq610con1}
\end{eqnarray}
Finally, when the material is time-symmetric, equations (\ref{eq635recabb}) and (\ref{eq636recabb}) reduce to 
$\alphab_A({\bf x},t) = \alphab_B({\bf x},t)$ and $\betab_A({\bf x},t) = \betab_B({\bf x},t)$,
which implies that the subscripts $A$ and $B$ can be dropped from the Green's functions in equations (\ref{eq610con}) and (\ref{eq610con1}), hence
\begin{eqnarray}
\G_\Phi({\bf x}_B,-t_B;{\bf x}_A,-t_A)&=&\{\G_\Phi({\bf x}_A,t_A;{\bf x}_B,t_B)\}^t,\label{eq610conag}\\
\G_\Phi({\bf x}_B,-t_B;{\bf x}_A,-t_A)&=&\G_\Phi^a({\bf x}_B,t_B;{\bf x}_A,t_A).\end{eqnarray}
Equations (\ref{eq610con}) and (\ref{eq610con1}) are consistent with established situations.
The analysis is very similar to that in section \ref{Sec4a} and is not explicitly given here.

\section{Numerical example of source-receiver reciprocity in a space- and time-variant material}\label{Sec6}

\begin{figure}[h]
\centerline{\hspace{4cm}\epsfxsize=10 cm \epsfbox{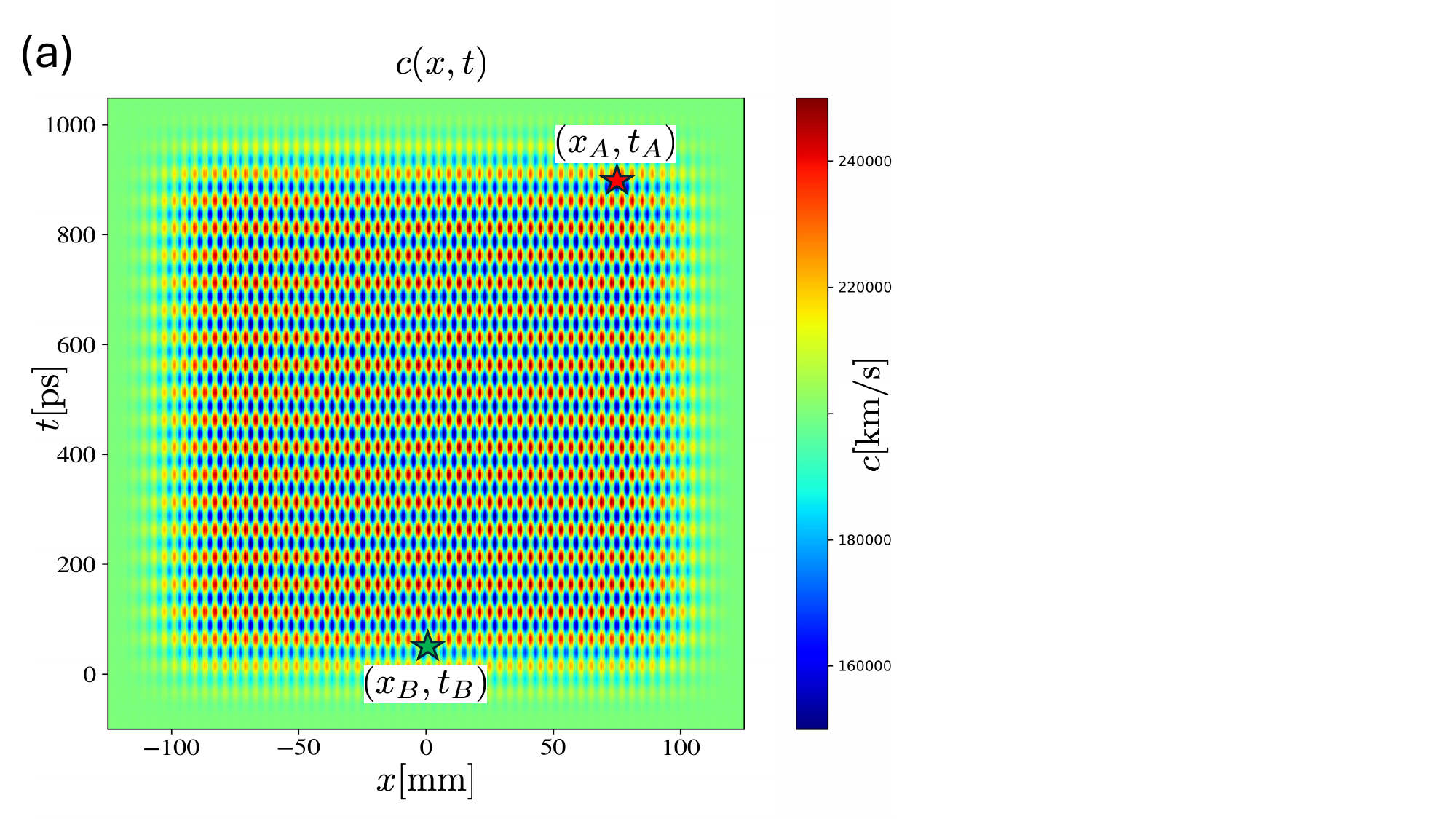}\hspace{-3.5cm}\epsfxsize=10 cm \epsfbox{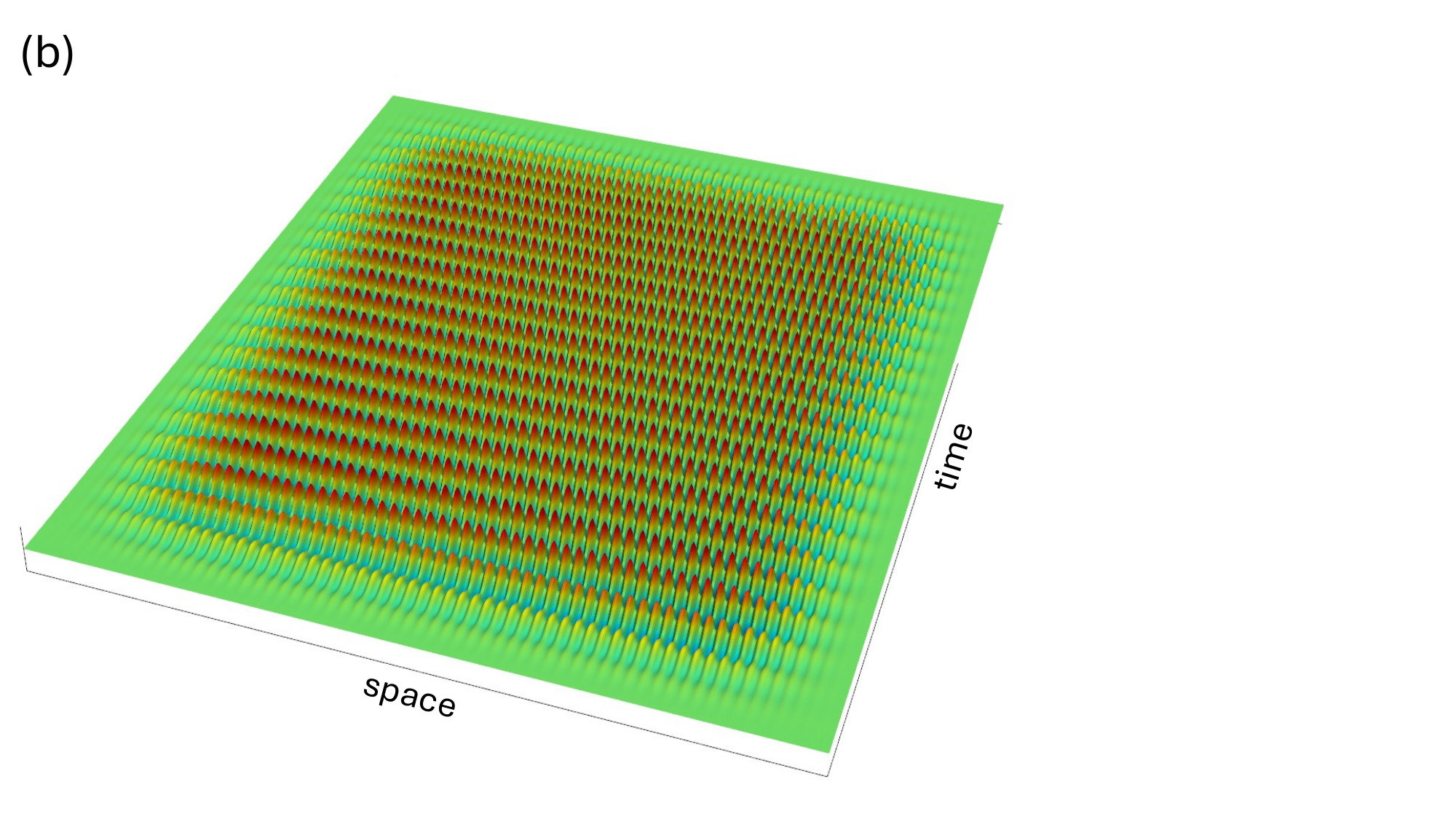}}
\caption{(a) Space- and time-variant propagation velocity $c(x,t)$. (b) Perspective view of Figure (a). }
\label{Figure4}
\end{figure}

We illustrate the source-receiver reciprocity relation of equation (\ref{eq610}) with a numerical example. For convenience we consider a one-dimensional isotropic material.
The space- and time-variant propagation velocity $c=(\varepsilon\mu)^{-1/2}$ is shown in Figure \ref{Figure4}. 
It is defined as $c(x,t)=c_0+c_1\{\sin(2\pi t/t_0)+\sin(2\pi x/x_0)\}$,
with $c_0=2*10^8$ m/s, $c_1=0.3*10^8$ m/s,  $t_0=50$ ps and $x_0=4$ mm.
A taper is applied at the edges of the model. Outside the range of the model shown in Figure \ref{Figure4}, 
the material is homogeneous and stationary, with propagation velocity $c_0=2*10^8$ m/s. 
The red and green stars in Figure \ref{Figure4}(a) indicate the coordinates $(x_A,t_A)=(75\,\rm{mm},900\,\rm{ps})$ and $(x_B,t_B)=(0\,\rm{mm},50\,\rm{ps})$, respectively.

\begin{figure}[h]
\centerline{\hspace{6cm}\epsfxsize=12 cm \epsfbox{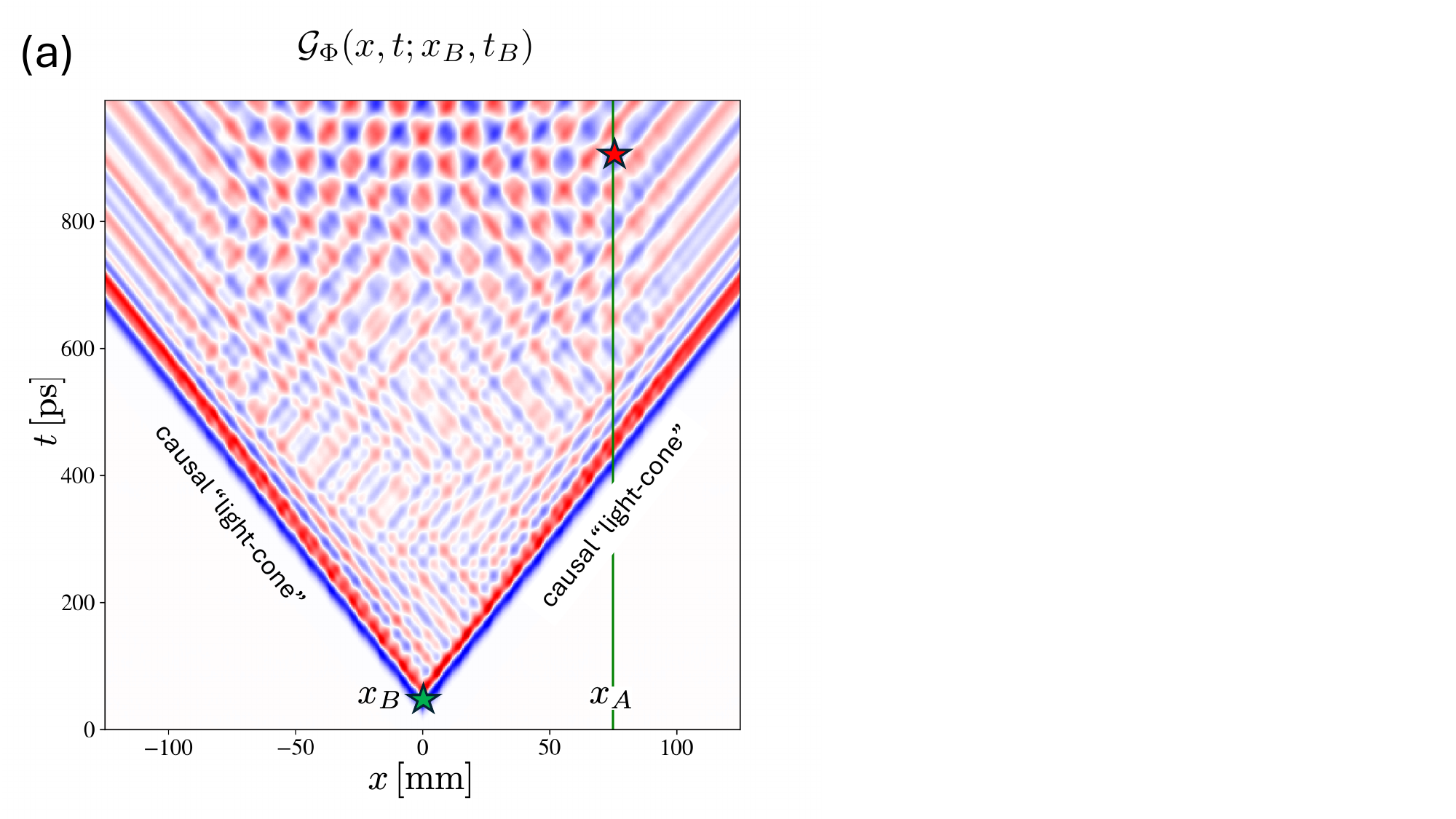}\hspace{-5cm}\epsfxsize=12 cm \epsfbox{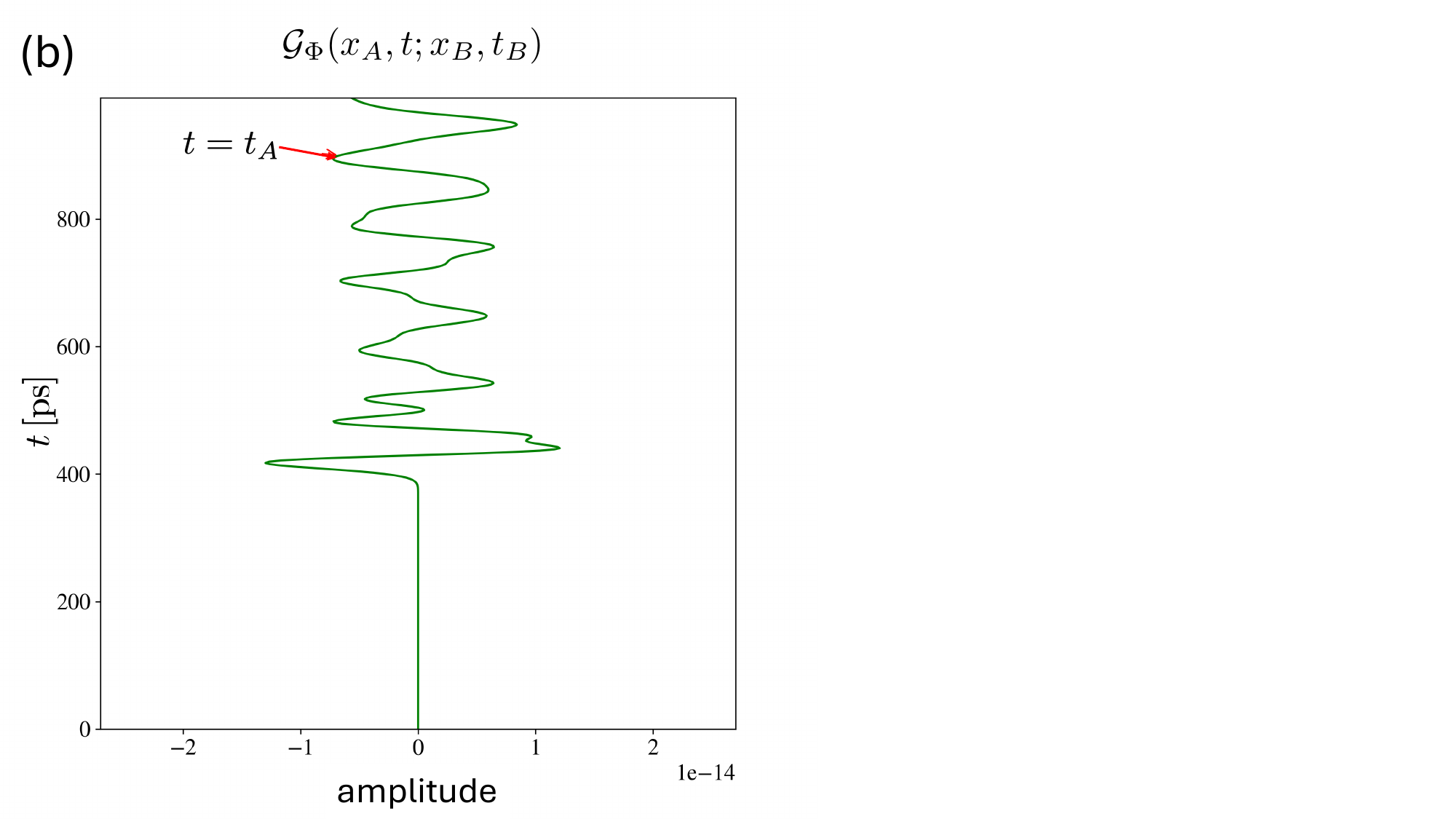}}
\caption{(a) The causal Green's function ${\cal G}_\Phi(x,t;x_B,t_B)$. (b) Cross-section of Figure (a) at $x=x_A$. }
\label{Figure5}
\end{figure}

To model the Green's functions, we use a finite-difference implementation of the 1D scalar version of equation (\ref{eq15}), with ${\cal L}$ defined in equation (\ref{eq912}),
where (for TM waves) $\alpha=\mu$ and $\beta=\varepsilon$ (column II of Table \ref{table1}). For convenience we take $\mu$ constant 
($\mu_0=1.257*10^{-6}$ N/A$^2$) and we define
$\varepsilon$ as $\varepsilon(x,t)=1/\{\mu_0 c^2(x,t)\}$. The modelled scalar causal  Green's function ${\cal G}_\Phi(x,t;x_B,t_B)$ is shown in Figure \ref{Figure5}(a). 
For this display, it has been convolved (along the receiver time $t$) 
with a wavelet with a central frequency of  $20$ GHz. 
Red and blue colors denote positive and negative amplitudes, respectively.
The source, indicated by the green star, is chosen at $(x_B,t_B)=(0\,\rm{mm},50\,\rm{ps})$. 
Figure \ref{Figure5}(a) clearly shows the direct waves, forming the causal light cone, and the scattered waves inside this cone.
The response for a receiver at $x_A$,
i.e., ${\cal G}_\Phi(x_A,t;x_B,t_B)$, is shown in Figure \ref{Figure5}(b). 
This is a cross-section of  Figure \ref{Figure5}(a) along the green line at $x=x_A$. 
The red arrow in Figure \ref{Figure5}(b) indicates the response at $t=t_A$, i.e., ${\cal G}_\Phi(x_A,t_A;x_B,t_B)$.

\begin{figure}[h]
\centerline{\hspace{6cm}\epsfxsize=12 cm \epsfbox{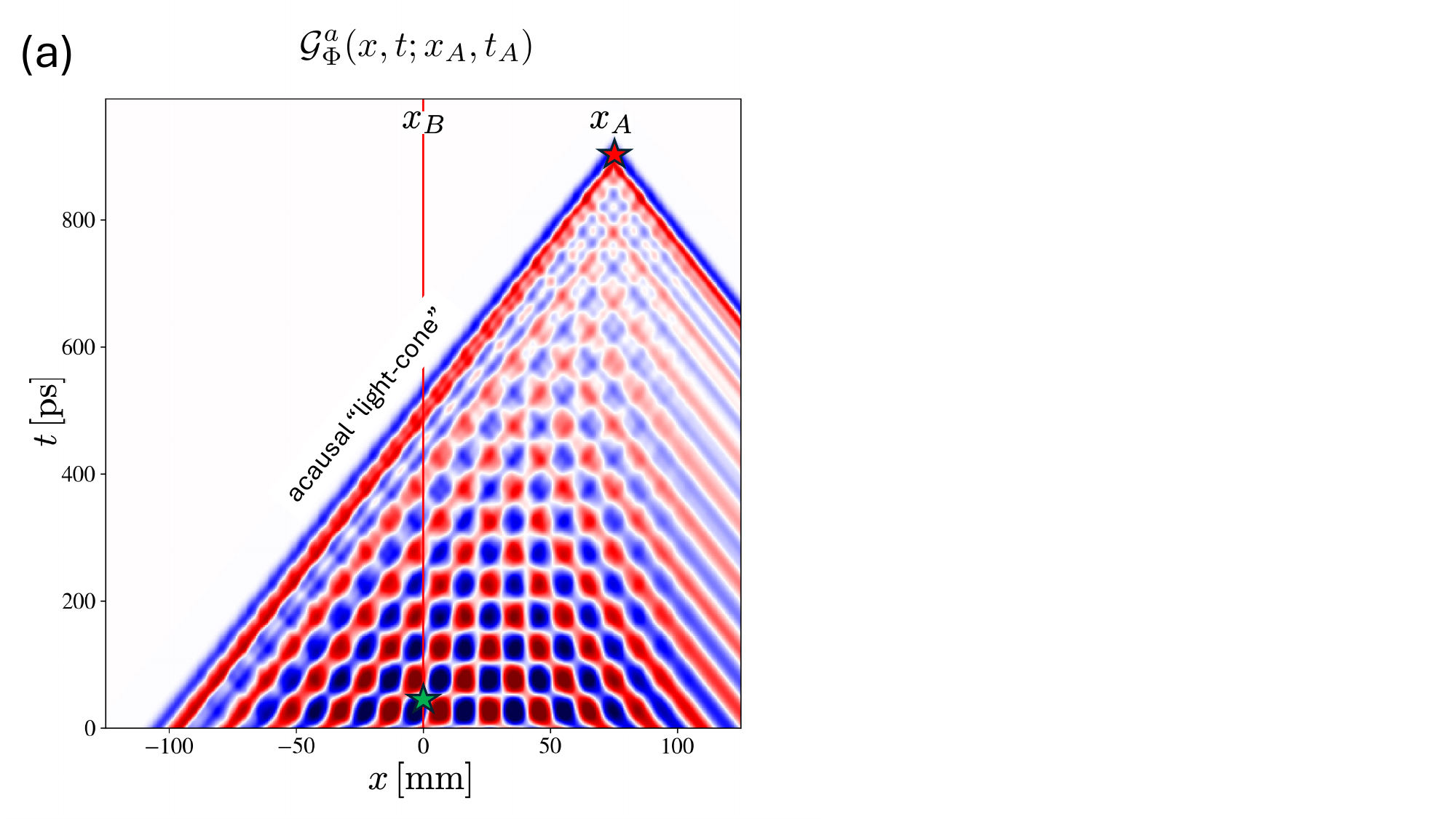}\hspace{-5cm}\epsfxsize=12 cm \epsfbox{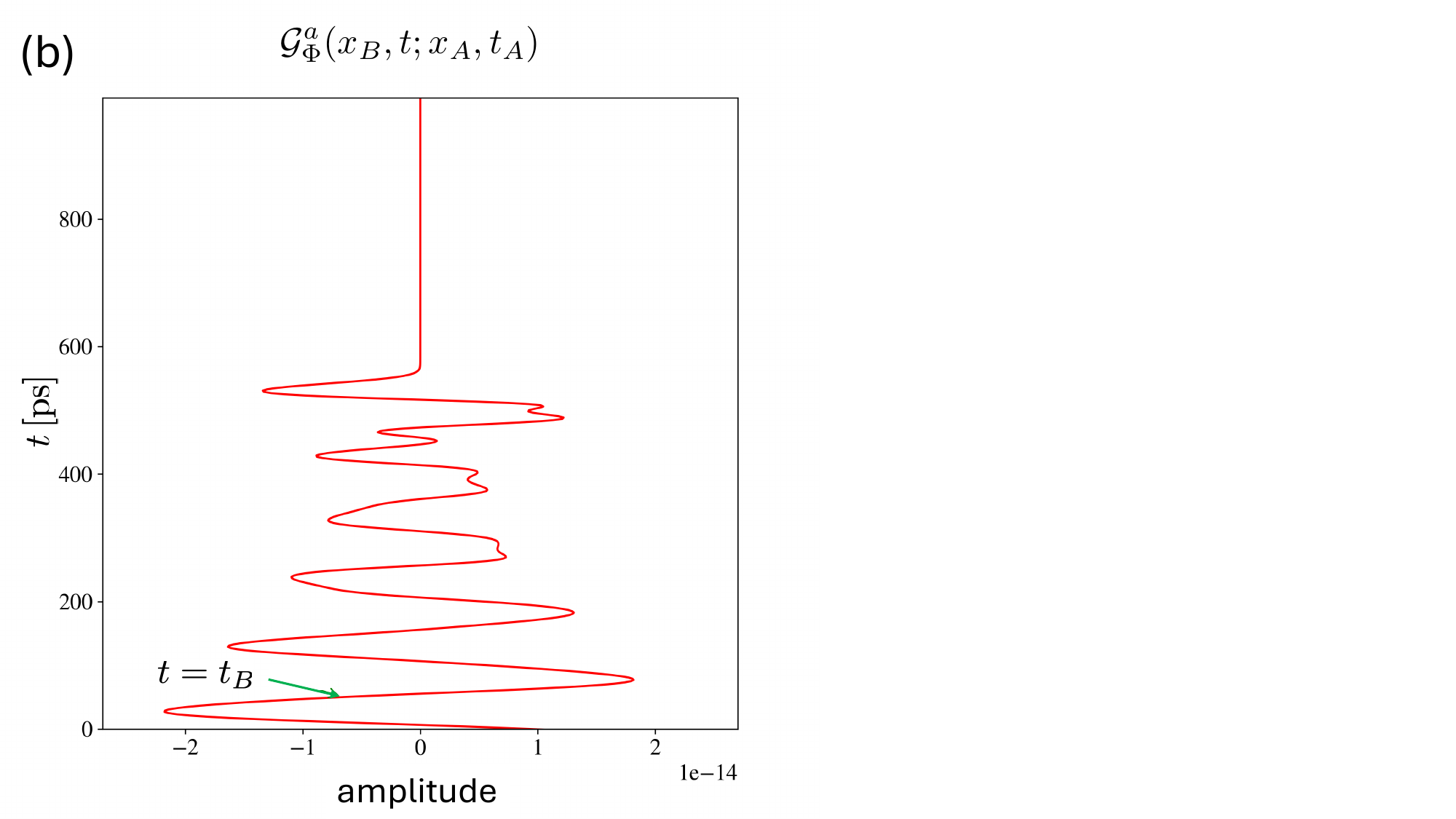}}
\caption{(a) The acausal Green's function ${\cal G}_\Phi^a(x,t;x_A,t_A)$. (b) Cross-section of Figure (a) at $x=x_B$. }
\label{Figure6}
\end{figure}

The modelled scalar acausal  Green's function ${\cal G}_\Phi^a(x,t;x_A,t_A)$, convolved with the same wavelet (along the source time $t_A$),
is shown in Figure \ref{Figure6}(a). 
The sink, indicated by the red star, is chosen at $(x_A,t_A)=(75\,\rm{mm},900\,\rm{ps})$. The response for a receiver at $x_B$,
i.e., ${\cal G}_\Phi^a(x_B,t;x_A,t_A)$, is shown in Figure \ref{Figure6}(b).
This is a cross-section of  Figure \ref{Figure6}(a) along the red line at $x=x_B$.
The green arrow in Figure \ref{Figure6}(b) indicates the response at $t=t_B$, i.e., ${\cal G}_\Phi^a(x_B,t_B;x_A,t_A)$. 
According to the reciprocity relation of equation (\ref{eq610}),
this is equal to the response indicated by the red arrow in Figure \ref{Figure5}(b).

\begin{figure}[h]
\centerline{\hspace{6cm}\epsfxsize=12 cm \epsfbox{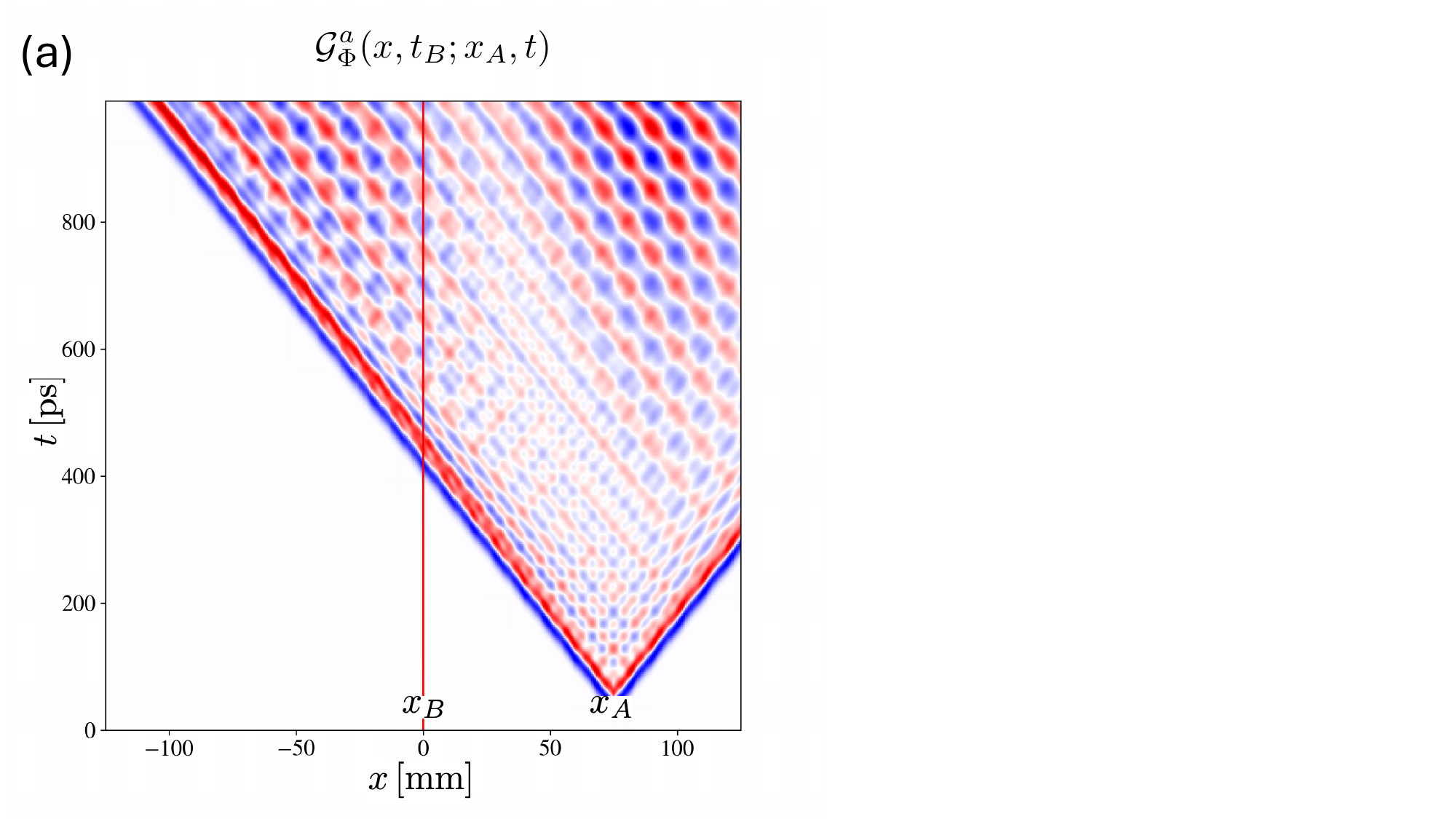}\hspace{-5cm}\epsfxsize=12 cm \epsfbox{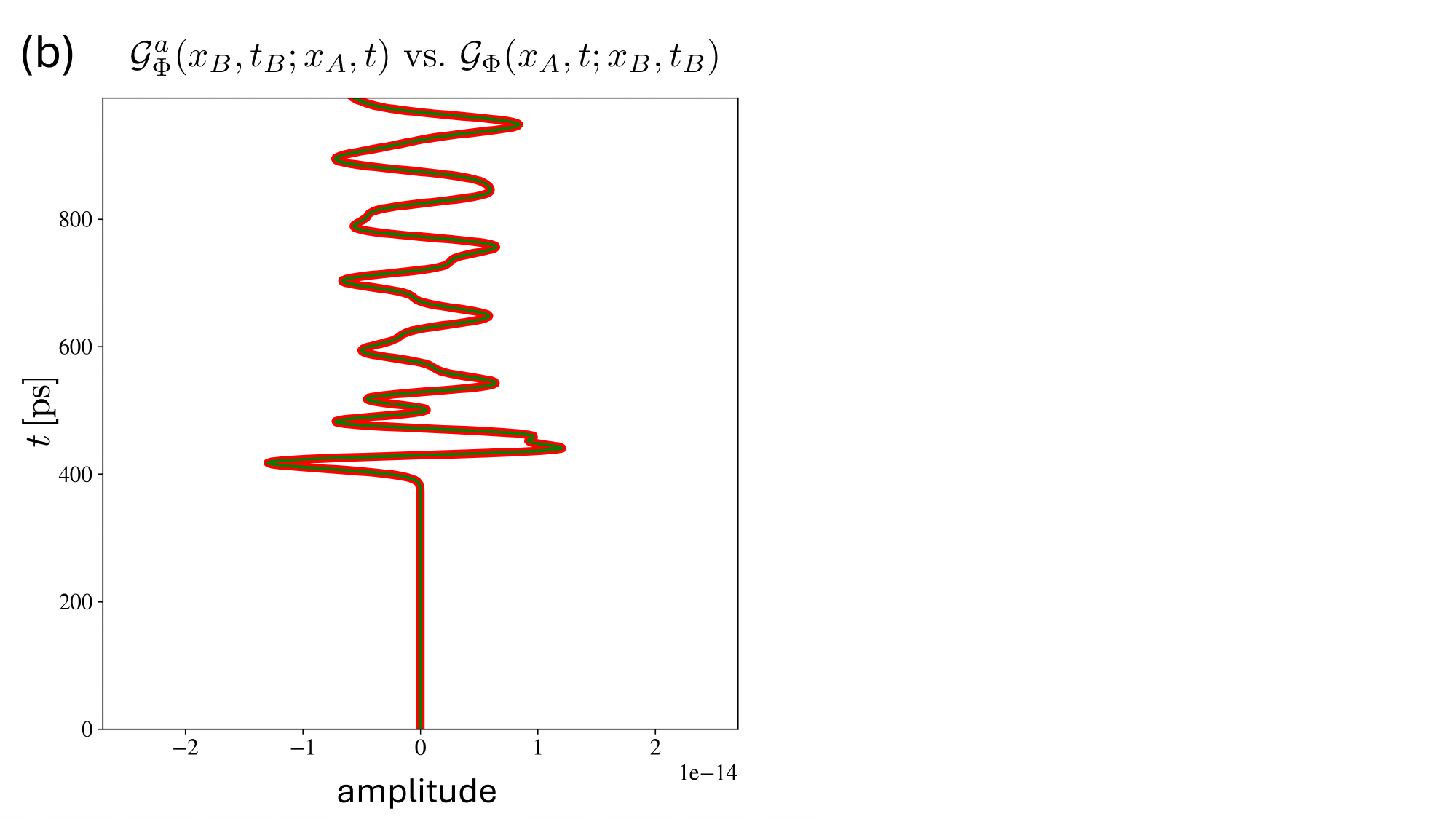}}
\caption{(a) The acausal Green's function ${\cal G}_\Phi^a(x,t_B;x_A,t)$. (b) Cross-section of Figure (a) at $x=x_B$, in red, compared with
cross-section of Figure \ref{Figure5}(a) at $x=x_A$, in green.}
\label{Figure7}
\end{figure}

In addition to comparing the two Green's functions at a single point (the arrows in Figures  \ref{Figure5}(b) and \ref{Figure6}(b)), 
we also include a trace-by-trace comparison. To this end, consider the modelled scalar acausal  Green's function ${\cal G}_\Phi^a(x,t_B;x_A,t)$
(convolved with the wavelet along the source time $t$)
in Figure \ref{Figure7}(a). Note that here the time  of the sink, $t$, is variable, whereas that of the receiver, $t_B$, is constant
(hence, Figure \ref{Figure7}(a) has been obtained by repeated numerical modelling for different sink times $t$, 
selecting the responses at one-and-the-same receiver time $t_B$ from all modelling results, 
storing these as a function of time $t$, followed by a convolution with the wavelet along $t$).
The response for a receiver at $x_B$, i.e., ${\cal G}_\Phi^a(x_B,t_B;x_A,t)$, is shown in red in Figure \ref{Figure7}(b).
This is a cross-section of  Figure \ref{Figure7}(a) along the red line at $x=x_B$. Figure \ref{Figure7}(b) also shows the causal response
${\cal G}_\Phi(x_A,t;x_B,t_B)$ in green, taken from Figure \ref{Figure5}(b). Note that these responses fully overlap each other.
According to the reciprocity relation of equation (\ref{eq610}), these responses should indeed be identical for all $t$.

\section{Conclusions}\label{Sec7}

The main result of this paper is the unified source-receiver reciprocity relation of equation (\ref{eq610}), which relates a causal Green's function with its source
at $({\bf x}_B,t_B)$ and a receiver at $({\bf x}_A,t_A)$, to an acausal Green's function with its sink at $({\bf x}_A,t_A)$ and a receiver at $({\bf x}_B,t_B)$.
Both Green's functions are defined in one-and-the-same anisotropic, space- and time-variant material. Equation (\ref{eq610}) holds when
the material parameters are continuously varying with space and time, and in the presence of pure space boundaries, pure time boundaries 
and smoothed versions of space-time boundaries. Arbitrary step-like space-time boundaries are excluded. We demonstrated that the
source-receiver reciprocity relation of equation (\ref{eq610}) is consistent with established source-receiver reciprocity relations for the limiting situations of
a stationary, space-variant material and of a homogeneous, time-variant material. A second unified source-receiver reciprocity relation (equation (\ref{eq610con})) 
relates a causal Green's function to a time-reversed Green's function in a time-reversed material.

The source-receiver reciprocity relations are special cases of the more general reciprocity theorems of the correlation type (equation (\ref{eq347})) 
and of the convolution type (equation (\ref{eq212})). We showed that in both theorems, the terms on the left-hand sides vanish under specific conditions
(which we used for the derivation of the  source-receiver reciprocity relations). However, in more general settings, the left-hand sides need not be zero.
In particular, the second terms on the left-hand sides of both theorems contain Kirchhoff-type boundary integrals. Hence, equations
(\ref{eq347}) and (\ref{eq212}) form a basis for deriving Kirchhoff-type wave-field representations for anisotropic, space- and time-variant materials. 
Such representations, in combination with the source-receiver reciprocity relations derived in this paper, 
form a basis for generalizing advanced wave-field methodologies, such as time-reversed imaging 
\cite{Fink92IEEE, Draeger99JASA, DeRosny2002PRL, Bacot2016NP, Fink2017EPJ,  Hidalgo2023PRL, Bal2019SIAM, Wapenaar2026JASA} 
and Green's function retrieval by cross-correlation 
\cite{Weaver2001PRL, Campillo2003Science, Wapenaar2003GEO, Snieder2004PRE, Schuster2004GJI, VanManen2005PRL}, to anisotropic, space- and time-variant materials.

\section*{Data availability / use of AI}

No data were used for the research described in the article. The authors built upon input from OpenAI 
to extend the first author’s theory \cite{Wapenaar2025RS, Wapenaar2026PIER, Wapenaar2024WM} to space- and time-varying materials. 
The authors are responsible for the content and did not use AI for the writing of this paper.

\end{document}